\documentclass[twocolumn,
english,
aps,
pra,
10pt,
longbibliography,
superscriptaddress,
amsmath,
amssymb,
floatfix
]{revtex4-2}
\usepackage{float}

\usepackage[utf8]{inputenc}
\usepackage[english]{babel}
\usepackage[T1]{fontenc}

\usepackage{graphicx}
\usepackage{amsmath}
\usepackage{amssymb}
\usepackage[colorlinks=true,urlcolor=blue,citecolor=blue,linkcolor=blue]{hyperref}
\usepackage{braket}
\usepackage{tikz}
\usetikzlibrary{arrows.meta}
\usepackage{bm}
\usepackage{booktabs}

\usepackage[section]{placeins} % separate plots by section

\usetikzlibrary{shapes,arrows,positioning,fit,backgrounds}

\begin{document}

\title{Constraint preserving quantum circuits for credit line optimization}

% \author{IBM+AMEX}
% \affiliation{IBM Research Europe - Zurich, Rüschlikon 8803, Switzerland} % Add full author list, affiliations as per quantumarticle syntax

\author{Andras Ferenczi}
\affiliation{American Express}

\author{Dagen Wang}
\affiliation{American Express}

\author{Mariya Bessonova}
\affiliation{American Express}

\author{Guillermo Mijares Vilariño}
\affiliation{IBM Quantum}

\author{Alberto Maldonado Romo}
\affiliation{IBM Quantum}

\author{Vaibhaw Kumar}
\affiliation{IBM Quantum}

\author{Amol Deshmukh}
\affiliation{IBM Quantum}

%\date{\today}

\begin{abstract}
In the banking sector, credit line optimization can be formulated as a constrained
combinatorial optimization problem.
Here, customers are assigned credit levels subject to budget, risk, and return
constraints. The resulting models are typically solved with classical optimization
solvers, such as CPLEX.
However, as the number of customers grows, classical solvers can struggle to find
optimal credit level assignments.
Here, we show a full end-to-end pipeline to tackle these constrained optimization
problems with quantum computers.
In particular, we combine multiple constraint encoding strategies, such as one-hot
encodings with iterative XY-mixers, and unbalanced penalization to handle each
constraint in a hardware-friendly fashion. We show on quantum hardware with up to 120
qubits that our unbalanced penalization, supporting multiple penalty factors, beats a
hinge-loss encoding.
Our results show that credit line optimization may be an interesting problem to investigate further to seek a practical quantum advantage.
\end{abstract}

\maketitle
\section{Introduction}
Credit card companies face significant challenges in expanding their card portfolios and managing credit lines for customers within a specific population or geographic area.  Identifying creditworthy prospective cardholders and managing credit exposure throughout the customer lifecycle require sophisticated computational models that  balance expected revenue against default risk~\cite{egger2021creditrisk}. These models must be evaluated repeatedly under different scenarios~\cite{egger2020finance}. Prior classical work in this space includes Markov decision process formulations for dynamic, account-level credit-line management~\cite{trench2003managing,so2011modelling}. In this work, we formulate joint credit-line decisioning as a combinatorial optimization problem characterized by a quadratic objective, and Hamming-weight-preserving and inequality constraints.  Such problems can rapidly become intractable for classical solvers as the number of customers grows~\cite{abbas2024challenges}.

Constrained combinatorial optimization problems are often handled by converting constraints into penalty terms, frequently resulting in a quadratic unconstrained binary optimization (QUBO) formulation ~\cite{glover2022quantum,braine2021transaction}. An attractive quantum-native scheme for handling constraints is the use of constrained mixer circuits within a variational quantum algorithm, such as the Quantum Alternating Operator Ansatz (QAOA) framework~\cite{hadfield2019quantum, farhi2014quantum,hen2016driver}. Within this framework, one-hot encoding circuits to handle Hamming weight constraints are particularly useful because the corresponding mixer acts only within the subspace of valid, constant-Hamming-weight bitstrings. Therefore, the quantum state remains feasible throughout the optimization and the penalty terms required by a QUBO formulation become unnecessary.

Wang \textit{et al.}~\cite{wang2020xy} show that XY-mixers 
admit exact implementations in circuit depth $O(\kappa)$, where $\kappa$ is the number of qubits per one-hot group, and identify 
the generalized W-state as a good initial state. Fuchs 
\textit{et al.}~\cite{fuchs2022constrained,bartschi2020grover} develop a unified framework for arbitrary constraint-preserving mixers, experimentally 
validated by Niroula \textit{et al.}~\cite{niroula2022constrained} and 
He \textit{et al.}~\cite{he2023alignment}, who demonstrate that 
initializing in the ground state of the mixer Hamiltonian dramatically 
improves performance. Recent advances integrate XY-mixers with 
warm-starting, counterdiabatic driving, and Lie-algebra 
analyses~\cite{Kordonowy_2026,ruan2025xy,Egger2021warmstartingquantum}, further enhancing 
scalability for cardinality-constrained problems.

Despite these advances, two practical challenges persist. First, 
performance is highly sensitive to initial-state alignment: deviations 
from the ground state of the mixer Hamiltonian cause rapid degradation 
of feasibility and approximation quality~\cite{he2023alignment, 
bucher2026constrained}. Second, hardware compilation remains costly: 
exact one-hot implementations scale as $O(\kappa)$ depth per layer, 
and routing on sparse connectivities introduces prohibitive SWAP 
overhead. In this work we address both limitations.

Since the performance of constrained mixers depends heavily on the initial state \cite{bucher2026constrained}, we use Reconfigurable Beam Splitter (RBS) gates to create a superposition of feasible states as the initial state, combined with the XY mixer. Variational training is performed on a classically simulable circuit. The optimized parameters are then used to warm-start a short variational run on the larger circuits executed on quantum hardware. The loss function of the quantum samples is computed classically to avoid estimating the energy of a cost Hamiltonian. For problems with inequality constraints, this is particularly convenient since the Hamiltonian for such a system requires additional qubits to handle slack variables in the resulting QUBO. For the hardware runs, apart from using advanced compilation and error suppression schemes, we propose a problem-informed error mitigation scheme. Inspired by the self-consistent recovery scheme \cite{robledo2025chemistry}, we propose a scheme which attempts to converge to a set of sample average bit values over multiple iterations by carrying out bit flips informed by the problem constraints and cost function. This entire quantum-classical stack allows us to obtain near optimal feasible solutions with up to 120 qubits using IBM Heron processors. 

Our contributions are (i) formulating credit line optimization as a 
Hamming-weight-preserving constrained combinatorial problem with a 
tailored constraint-preserving quantum circuit; (ii) a hardware-efficient 
circuit combining RBS-gate initial-state preparation, XY mixers, 
Hamiltonian truncation, and saturation-based reordering, achieving 
near-constant two-qubit depth after compilation to IBM's Heron topology; 
(iii) a parameter-transfer scheme ~\cite{montanez2024transfer} in which angles optimized on a small 
MPS-simulated instance warm-start variational training on larger hardware 
circuits; (iv) an extension of the unbalanced-penalization 
encoding~\cite{montanez2024unbalanced}; and (v) a post-processing 
pipeline combining self-consistent recovery with an iterative 
warm-started XY mixer, yielding solutions within 5\% of the CPLEX 
optimum under the hinge-loss encoding.

The paper is organized as follows: 
Secs.~\ref{sec:problem} and~\ref{sec:workflow} describe the problem 
formulation and proposed quantum scheme; Sec.~\ref{sec:Results} 
presents the results; and Sec.~\ref{sec:conclusions} concludes. 

\section{Classical problem formulation}
\label{sec:problem}

In credit line optimization, we must assign a credit line level to each existing customer. 
Let $c_{ij}$ be the credit amount corresponding to level $j$ for a 
customer indexed as $i$. The binary decision variable $x_{ij} \in \{0, 1\}$ 
is $1$ if customer $i$ is assigned credit level $j$, and $0$ otherwise. 
The goal is to minimize the objective

\begin{align} \label{objective general}
    O(\mathbf{x}) := \sum_{i=0}^{n-1} \sum_{k=0}^{n-1} \left(\sum_{j=0}^{\ell_i} c_{ij} \, x_{ij}\right) \Lambda_{ik} \left(\sum_{l=0}^{\ell_k} c_{kl} \, x_{kl}\right),
\end{align}

\noindent where $\Lambda_{ik}$ is the loss covariance~\cite{egger2021creditrisk} between customers $i$ and $k$. A customer $i$ can be assigned only one level of credit line increase, i.e.,
\begin{equation} \label{equality constraints}
    \sum_{j=0}^{\ell_i} x_{ij} = 1 \quad \forall i = 1, \ldots, n.
\end{equation}
This is called a \emph{one-hot} constraint: exactly one variable per 
customer is set to $1$ and all others to $0$.

Additionally, the problem includes a budget constraint and a return guarantee constraint. The budget constraint makes sure that the total credit line increase for all customers cannot exceed $C$, i.e.
\begin{equation} \label{cost constraint}
    \sum_{i=0}^{n-1} \sum_{j=0}^{\ell_i} c_{ij} x_{ij} \le C.
\end{equation}

\noindent Moreover, the return guarantee constraint states that the total return exceeds a given threshold, $R$, i.e.,

\begin{equation} \label{return constraint}
    \sum_{i=0}^{n-1} r_i \sum_{j=0}^{\ell_i} c_{ij} x_{ij} \geq R.
\end{equation}
Here $r_i$ is the risk-adjusted expected return rate for customer $i$, a dimensionless per-dollar rate of return. It may be negative if a customer's expected credit loss outweighs their expected return. Consequently, $r_i c_{ij}$ is the expected dollar return from extending customer $i$ credit level $j$.

Instead of working with arbitrary credit line amounts $c_{ij}$, we simplify the choice of amount of increase by forcing levels to be in the range $0$ to $L_i$ in multiples of $b_i$. Hence, we replace $c_{ij}$ by $jb_i$ in Eqs. \eqref{objective general}, \eqref{cost constraint}, and \eqref{return constraint} where $j \in [0, L_i/b_i] = [0, \ell_i]$. In all experiments, we use $\ell_i = 2$ for all $i$, 
so that every customer has three credit levels, $j \in \{0, 1, 2\}$.

In our experiments the loss covariance matrix $\Lambda$ is generated by 
simulating $60$ time steps of historical returns for each customer and 
computing the sample covariance matrix. Specifically, each customer $i$ was 
assigned a mean return $\mu_i \sim \mathcal{N}(0.011, 0.01)$ and standard 
deviation $\sigma_i \sim \mathcal{U}(0.0005, 0.002)$, where returns at each 
time step were then drawn from $\mathcal{N}(\mu_i, \sigma_i)$.
Here $\mathcal{N}$ and $\mathcal{U}$ correspond to the normal and uniform distributions, respectively.
Parameter 
values are informed by \citet{adams2022creditcard}, who document that monthly 
returns on credit card assets average approximately $1.1\%$, with meaningful 
heterogeneity across customer segments. The range $\sigma_i \in [0.0005, 
0.002]$ reflects the relatively stable but non-zero volatility typical of 
retail credit portfolios over short horizons. This approach captures both 
individual customer risk profiles and correlations between customers. The maximum budget 

\begin{equation}
    C = \sum_{i=0}^{n-1}  b_i \, \ell_i \cdot 0.7
\end{equation}
represents $70\%$ of the maximum possible value of the left-hand side of Eq.~\eqref{cost constraint}, obtained when every customer 
is assigned their highest credit level $\ell_i$.

The minimum return is
\begin{equation}
    R = \sum_{i=0}^{n-1}  b_i \, \ell_i \max(r_i, 0) \cdot 0.5.
\end{equation}
We use $\max(r_i, 0)$ so that only customers with non-negative expected return contribute to this sum. This represents $50\%$ of the maximum possible value of the left-hand side of Eq.~\eqref{return constraint}, corresponding to the scenario where all customers receive their maximum credit level.

\subsection{Classical solver benchmarking} \label{sec:classical_benchmarking}

To establish a baseline for comparison and illustrate that the optimization problem is challenging to solve~\cite{koch2025qoblib}, we first benchmark CPLEX on instances with 5 to 95 customers.

\begin{figure}[ht]
    \centering
    \includegraphics[width=\linewidth]{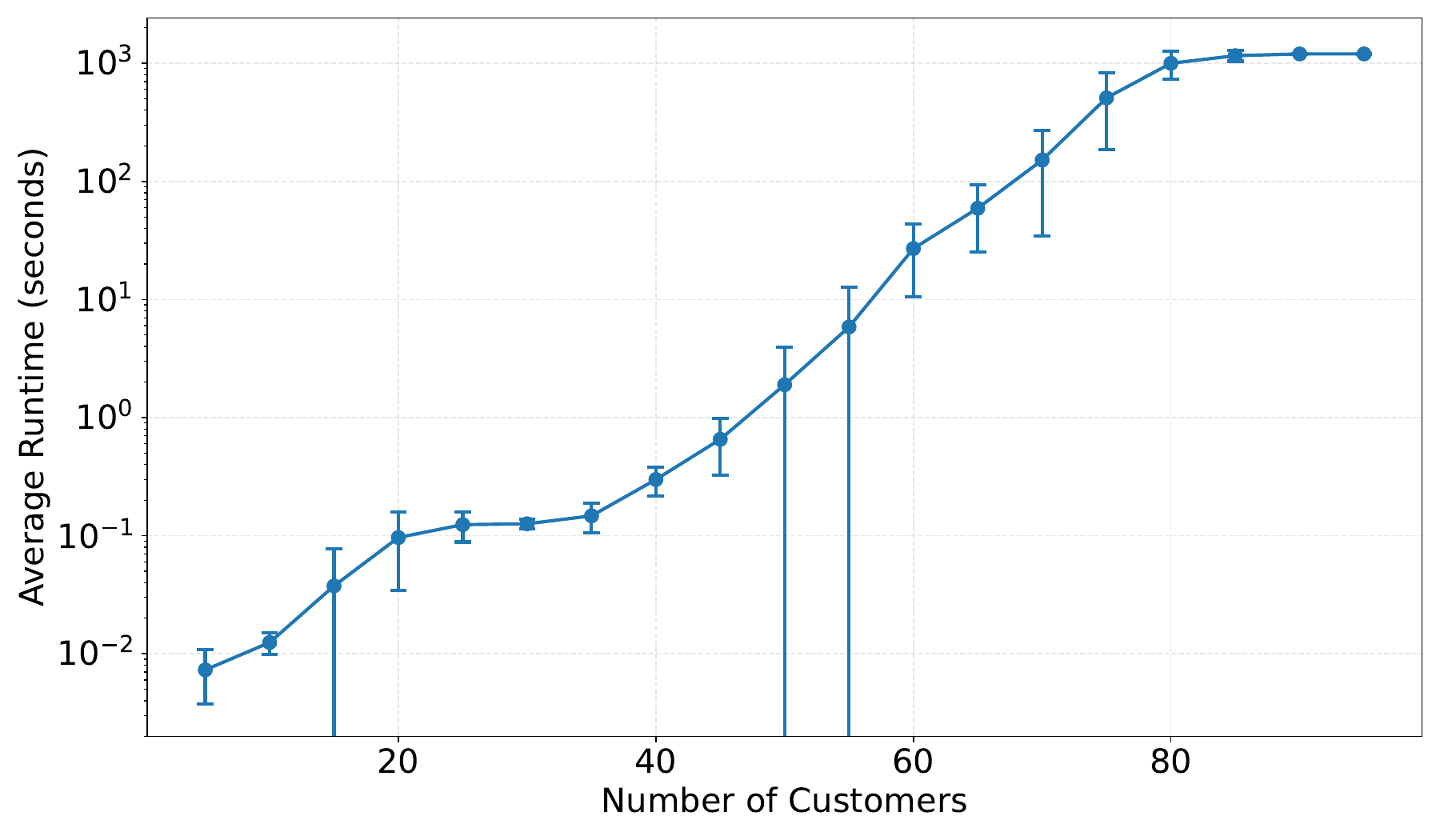}
    \caption{Average runtime over 50 different problems for each number of customers in logarithmic scale for CPLEX, with a time limit of $1200$ seconds. Error bars denote one standard deviation.}
    \label{fig:classical_benchmarking}
\end{figure}

Fig.~\ref{fig:classical_benchmarking} shows the average runtime 
for CPLEX on a logarithmic scale, with a time limit of $1200$ seconds per instance.
From five to 75 customers the average runtime increases linearly in logarithmic scale from $\sim10^{-2}$ seconds to $\sim10^{3}$ seconds.
This indicates an exponential growth of the runtime of CPLEX with the number of customers; the plateau visible beyond ${\sim}80$ customers reflects instances hitting the $1200$ seconds time limit before reaching the optimum.

\section{Workflow}
\label{sec:workflow}
The CPLEX results indicate that the problem may be difficult for classical solvers~\cite{koch2025qoblib}. Therefore, we explore a quantum heuristic to tackle credit line optimization. To this end we first formulate the classical problem as a quantum ground state problem for a two-local cost Hamiltonian:

\begin{equation}
\label{eq:Hc}
H_C = \sum_i h_i Z_i + \sum_{ij} J_{ij} Z_i Z_j.
\end{equation}
Here, $Z_i$ is the Pauli-$Z$ operator and $h_i$ and $J_{ij}$ are real coefficients. Iterative quantum optimization schemes are a promising approach to refine a solution to a combinatorial problem \cite{yuan2025iterative,maciejewski2026ndaws,maciejewski2025ndar,marshall2026qemcmc,lotshaw2026qite}.
Therefore, to find the ground state of $H_C$, we iteratively sample bitstrings from a parameterized quantum state prepared by 
the $p$-layer QAOA~\cite{hadfield2019quantum}.

\begin{equation}
  \ket{\psi_t(\bm\beta,\bm\gamma)}
  = \prod_{a=1}^{p} \left(\prod_{i=0}^{n-1} e^{-i\beta_a H_{\mathrm{XY, t}}^{(i)}}\right)\,U_C(\gamma_a)\;
    \ket{\psi_{\mathrm{init}, t}}.
  \label{eq:qaoa_state}
\end{equation}
Here $\ket{\psi_{\mathrm{init,t}}}$ is the Hamming-weight-preserving 
initial state, $U_C(\gamma)=e^{-i\gamma 
\tilde{H}_C}$ is the cost-layer unitary generated by a Hamiltonian $\tilde{H}_C$ based on $H_C$, and $H_{\mathrm{XY, t}}^{(i)}$ is the 
Hamming-weight-preserving mixer acting on the qubits corresponding to customer $i$. 
The mixer is restricted to the feasible subspace defined by the one-hot constraints in Eq.~\eqref{equality constraints} such that ideal samples satisfy this constraint by construction.

\begin{figure}[htbp]  % or [t] for top-of-page preference, [p] for page-of-floats, etc.
    \centering
    \includegraphics[width=0.5\textwidth]{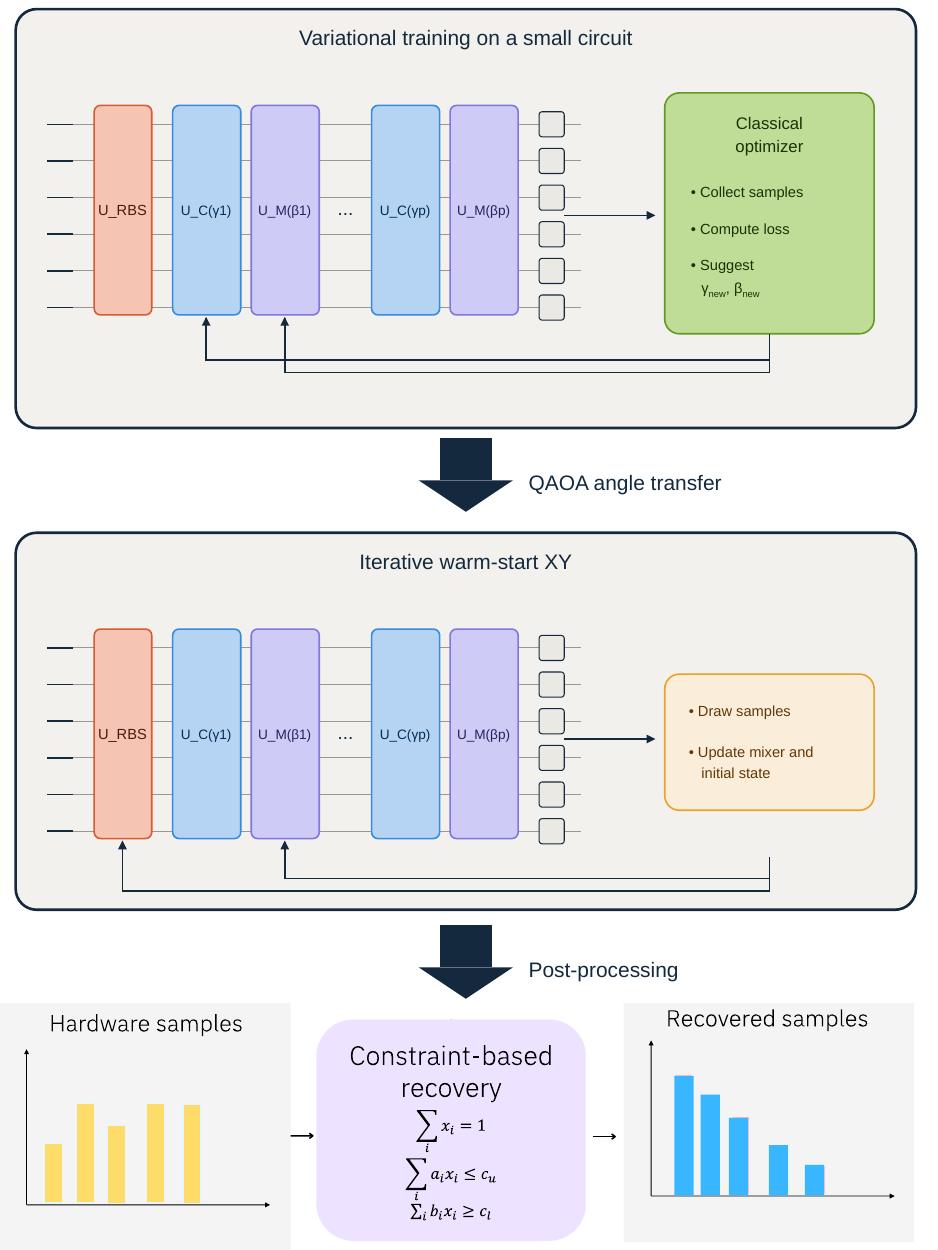}
    % Alternative widths if needed:
    % \includegraphics[width=0.95\textwidth]{figs/workflow_schematic.pdf}
    % or for exact full text width: \includegraphics[width=\linewidth]{...}
    \caption{General workflow using QAOA angle transfer from a small quantum circuit to a larger one to solve the main problem, with final post processing to find feasible states.}
    \label{fig:workflow}
\end{figure}

As depicted in Fig.~\ref{fig:workflow}, the workflow consists of three 
stages. First, we variationally train the QAOA angles on a simulable circuit using the Matrix 
Product State (MPS) simulator. Next, the optimized angles are 
transferred to a larger circuit and used to warm-start a shorter 
variational run on the target hardware. The quantum circuit is then iteratively biased towards promising regions of the solution space~\cite{bucher2026constrained} and finally, post-processing 
is applied via self-consistent recovery~\cite{robledo2025chemistry}. We 
describe each stage in detail in the following subsections.

\subsection{Hamiltonian formulation}

Following the steps from Appendix~\ref{sec:hamiltonian}, the optimization 
problem of Sec.~\ref{sec:problem} maps to the cost Hamiltonian

\begin{equation}
    H_C = H_O + H_{\textrm{eq}} + H_{\textrm{budget}} + H_{\textrm{return}},
    \label{eq:total_hamiltonian_main}
\end{equation}

where

{\small
\begin{equation}
    H_O = \sum_{i,k} \Lambda_{ik} \sum_{j,l}
            \frac{c_{ij}\, c_{kl}}{4}
            \left(I - Z_{ij} - Z_{kl} + Z_{ij}Z_{kl}\right),
            \label{eq:HO_main}
\end{equation}
\begin{equation}
\begin{split}
    H_{\textrm{eq}} = \lambda_{\textrm{eq}} \sum_{i=0}^{n-1}
              \Biggl[
                  \left(\tfrac{\ell_i - 1}{2}\right)^2
                  - \tfrac{\ell_i - 1}{2}\sum_{j} Z_{ij} \\
                  + \tfrac{1}{4}\sum_{j \neq j'} Z_{ij}Z_{ij'}
              \Biggr]
\end{split}
              \label{eq:Heq_main}
\end{equation}
\begin{equation}
    H_{\textrm{budget}} = \lambda_{b}
              \Biggl(
                  \alpha_b
                  - \frac{1}{2}\sum_{i,j} c_{ij}\, Z_{ij}
                  - \frac{1}{2}\sum_{a=-a_B^-}^{a_B^+} 2^a\, Z_{Ba}
              \Biggr)^2,
              \label{eq:Hbudget_main}
\end{equation}
\begin{equation}
    H_{\textrm{return}} = \lambda_{r}
              \Biggl(
                  \alpha_r
                  - \frac{1}{2}\sum_{i,j} r_i\, c_{ij}\, Z_{ij}
                  + \frac{1}{2}\sum_{a=-a_R^-}^{a_R^+} 2^a\, Z_{Ra}
              \Biggr)^2.
              \label{eq:Hreturn_main}
\end{equation}
}

with scalar offsets $\alpha_b := \frac{1}{2}\sum_{i,j} c_{ij}
              + \frac{1}{2}\sum_{a=-a_B^-}^{a_B^+} 2^a - C$ and $\alpha_r := \frac{1}{2}\sum_{i,j} r_i\, c_{ij}
              - \frac{1}{2}\sum_{a=-a_R^-}^{a_R^+} 2^a - R$.

While $H_O$ and $H_{\textrm{eq}}$ involve only the problem qubits, 
$H_{\textrm{budget}}$ and $H_{\textrm{return}}$ require binary slack variables ~\cite{braine2021transaction} 
$\{Z_{Ba}\}$ and $\{Z_{Ra}\}$ to convert the inequality constraints from Eqs.~\eqref{cost constraint} and ~\eqref{return constraint} into equalities. This entails $a_B = a_B^+ + a_B^- + 1$ and 
$a_R = a_R^+ + a_R^- + 1$ additional qubits, where $a_B^\pm$ and 
$a_R^\pm$ depend on the range and precision needed to represent the slack variables, which are not bounded without explicit rounding 
of the non-integer coefficients $c_{ij}$ and $r_i c_{ij}$. Beyond the qubit overhead, expanding 
Eqs.~\eqref{eq:Hbudget_main}--\eqref{eq:Hreturn_main} generates cross terms 
that couple every slack qubit to every problem qubit. This 
fully-connected structure is challenging to implement on quantum hardware. Furthermore, the slack qubits themselves have no 
natural place in the Hamming-weight-preserving mixer $H_{XY}$. A further issue is numerical: squared-violation penalties for badly violated constraints can reach values of order $10^6$, making the optimization landscape poorly conditioned. We therefore propose to avoid slack variables with either an \emph{unbalanced penalization}, see Sec.~\ref{sec:unbalanced}, or a \emph{hinge loss} evaluated classically on the quantum samples, see Sec.~\ref{sec:cost_func}.

\subsubsection{Unbalanced penalization}
\label{sec:unbalanced}

Unbalanced penalization~\cite{montanez2024unbalanced} removes the
need for slack variables. For an inequality with left-hand side $a^{\!\top}\bm{x}$ and bound $b$, we
distinguish two senses: \emph{less-than-or-equal} (LE), $a^{\!\top}\bm{x}\le b$,
and \emph{greater-than-or-equal} (GE), $a^{\!\top}\bm{x}\ge b$. Define the
\emph{sense-signed residual}
\begin{equation}
  h(\bm{x})=\sigma\,(b-a^{\!\top}\bm{x}),
  \label{eq:residual}
\end{equation}
where
\begin{equation}
  \sigma=\begin{cases}+1 & \text{LE},\\[-0.3em]
                      -1 & \text{GE}.\end{cases}
  \label{eq:sigma}
\end{equation}
For both senses, $h(\bm{x})\ge 0$ when $\bm{x}$ is a feasible solution and
$h(\bm{x})<0$ when $\bm{x}$ is infeasible. Unbalanced
penalization adds to the objective the single term
\begin{equation}
  \xi(\bm{x})=-\lambda_1\,h(\bm{x})+\lambda_2\,h(\bm{x})^2,
  \qquad \lambda_1,\lambda_2>0.
  \label{eq:penalty}
\end{equation}
As $h$ is a linear form in $\bm{x}$, $-\lambda_1 h$ contributes strictly to the linear coefficients $h_i$. Since $x_i^2 = x_i$ for binary variables, $\lambda_2 h^2$ contributes to both the linear coefficients $h_i$ and the quadratic couplings $J_{ij}$ of the QUBO formulation, meaning no new variables or higher-order couplings are created.

Eq.~\eqref{eq:penalty} is a second-order truncation of the one-sided
exponential barrier $e^{-h}\approx 1-h+\tfrac12h^2$~\cite{montanez2024unbalanced},
the smooth analogue of the ideal step penalty $\xi_{\mathrm{ideal}}(h)=0$ for
$h\ge0$, $+\infty$ for $h<0$, which a slack variable would enforce exactly but
which is non-polynomial and hence not QUBO-representable. Because $\xi$ is a convex parabola, it has a single minimum at
\begin{equation}
h^\star = \frac{\lambda_1}{2\lambda_2} > 0,
\label{eq:hstar}
\end{equation}
strictly inside the feasible region rather than at the boundary $h = 0$. This asymmetry is the origin of the name unbalanced penalization. Infeasible states ($h < 0$) are penalized with increasing energy as the violation grows. Feasible states, by contrast, are essentially unpenalized up to $h^\star$ and penalized again beyond it, so the two sides of the boundary end up weighted unequally. The ratio $\lambda_1/\lambda_2$ in Eq.~\eqref{eq:hstar} sets this feasible margin directly.

Because Eq.~\eqref{eq:penalty} only approximates the ideal step, it carries no exactness guarantee: if the multipliers are too small, an infeasible state can undercut the best feasible one, so $\lambda_1,\lambda_2$ must be chosen with this trade-off in mind. A sufficient (loose) condition for the global minimum to be feasible is that the smallest possible violation outweighs the
objective range,
\begin{equation}
\begin{array}{rcl}
  \lambda\,\Delta c &\gtrsim& \Delta f \\
  \Delta f &=& \max_{\bm{x}} f - \min_{\bm{x}} f \\
  \Delta c &=& \min\{|a_m| : a_m \neq 0\}
\end{array}
\label{eq:bound}
\end{equation}
where $\Delta c$ is the smallest nonzero coefficient magnitude in $a$. This is the granularity of $h$: the smallest amount by which $h(x)$ can change as $x$ moves between feasible and infeasible points. Operating far above Eq.~\eqref{eq:bound}, conversely, over-penalizes and flattens the landscape. 
The useful regime is therefore intermediate, and because Eq.~\eqref{eq:penalty} is sense-asymmetric (the residual Eq.~\eqref{eq:residual} flips sign between LE and GE) and different constraints carry different coefficient scales, a single global pair cannot serve all inequalities. 
Assigning one independent pair per sense yields the $\mathbb{R}_+^4$ encoding $\bm\lambda=[[\lambda_1^{\mathrm{LE}},\lambda_2^{\mathrm{LE}}],[\lambda_1^{\mathrm{GE}},\lambda_2^{\mathrm{GE}}]]$, and rescaling all coefficients to an $\mathcal{O}(1)$ range before building the Ising model keeps the objective and the penalties on a common, well-conditioned scale so the multipliers act as intended.

\subsubsection{Hinge loss} \label{sec:cost_func}

Because $H_C$ is diagonal in the computational basis, the cost of each sample is efficient to evaluate classically. We simplify $H_C$ by excluding constraints \eqref{cost constraint} and \eqref{return constraint}, which streamlines the QAOA implementation. We then enforce these restrictions directly within the classical objective function during angle optimization. This introduces a discrepancy between the Hamiltonian generating the QAOA and the objective. As a result, we lose the adiabatic guarantee to find the ground state in the limit $p\to\infty$ but gain an Ansatz that is easy to implement on hardware, resulting in a purely heuristic algorithm. The training objective evaluated on sample $\mathbf{x}^{(s)}$ is
\begin{equation}
    \tilde{O}(\mathbf{x}^{(s)}) := O(\mathbf{x}^{(s)}) +
    \lambda(L_{\text{budget}} + L_{\text{return}}),
    \label{eq:cost_function}
\end{equation}
where $L_{\mathrm{budget}}$ and $L_{\mathrm{return}}$ are hinge loss penalty terms for the two inequality constraints defined as 
\begin{align}
    L_{\mathrm{budget}} &:= \max\!\big(0,\; g_{\text{budget}}(\mathbf{x}^{(s)}) - C\big), \\
    L_{\mathrm{return}} &:= \max\!\big(0,\; R - g_{\text{return}}(\mathbf{x}^{(s)})\big).
\end{align} 
and $\lambda = \sum_{i=0}^{n-1} \sum_{k=0}^{n-1} \left(b_i \sum_{j=0}^{\ell_i} j \right) |\Lambda_{ik}|
    \left(b_k \sum_{l=0}^{\ell_k} l \right) $ is a penalty coefficient. In both cases we replace the plain
sample mean by the risk-aware Conditional Value at Risk at level $\alpha$ (CVaR$_\alpha$), motivated by
empirical and theoretical evidence of better convergence and robustness
to hardware noise~\cite{barkoutsos2020improving, Barron_2024,Amaro_2022}.
CVaR$_\alpha$ is the mean of the lowest $\alpha$-tail of the cost value
distribution of the samples, which quantifies the expected value of the
best outcomes:
\begin{equation}
\text{CVaR}_\alpha = \frac{1}{\lfloor \alpha N_{\text{shots}} \rfloor}
\sum_{i=1}^{\lfloor \alpha N_{\text{shots}} \rfloor} \mathcal{O}_{(i)},
\end{equation}
where $\mathcal{O}_{(1)} \leq \mathcal{O}_{(2)} \leq \cdots$ are sorted
sample objective function values. Circuit parameter updates using
CVaR$_\alpha$ are carried out by the COBYLA optimizer~\cite{Powell1994,2020SciPy-NMeth}.

\subsection{Circuit construction}
\label{sec:circuit_construction} 

\subsubsection{Initial state} \label{sec:initial_state}

Since the one-hot constraint~\eqref{equality constraints} requires 
each customer $i$ to be assigned exactly one credit level, we 
represent customer $i$ by $\ell_i + 1$ qubits, one per credit 
level. These qubits form a \emph{customer block}, initialized to a 
superposition over all one-hot states:
\begin{equation} \label{equal_superposition}
|\psi_{\text{init}, t}^{(i)}\rangle = 
\sum_{l=0}^{\ell_i} \sqrt{P_{il}^{(t)}} \, |e_l^{(i)}\rangle,
\end{equation}
where $|e_l^{(i)}\rangle$ is the computational basis state of block 
$i$ in which the qubit corresponding to $x_{il}$ is set to $1$ and 
all other qubits $x_{ij}$, $j \neq l$, are set to $0$, and 
$P_{il}^{(t)}$ is the probability of assigning credit level $l$ to 
customer $i$ at iteration $t$, with $\sum_{l=0}^{\ell_i} 
P_{il}^{(t)} = 1$. The full initial state is the tensor product 
over all customer blocks,
\begin{equation}
|\psi_{\text{init}, t}\rangle = \bigotimes_{i=0}^{n-1} 
\sum_{l=0}^{\ell_i} \sqrt{P_{il}^{(t)}} \, |e_l^{(i)}\rangle.
\end{equation}
This state ensures that only feasible states satisfying the one-hot 
constraints~\eqref{equality constraints} are explored throughout 
the optimization~\cite{bucher2026constrained}.

The probabilities $P_{il}^{(t)}$ are updated at each iteration based 
on solutions sampled from the circuit, progressively biasing the 
initial state towards promising credit level assignments. At each 
iteration a set of $M$ samples is drawn, from which the updated 
probabilities are computed via Boltzmann weights:
\begin{equation} \label{Boltzmann}
    P_{il}^{(t+1)} = \frac{1}{Z}\sum_{\mathbf{x}\in \mathcal{S}^{(t)}} 
    e^{-\beta_T \tilde{O}(\mathbf{x})/\Delta\tilde{O}(\mathcal{S}^{(t)})} 
    \mathbf{x}_{i,l},
\end{equation}
where $\mathbf{x}_{i,l}$ denotes the value of the $l$-th bit of the 
part of bitstring $\mathbf{x}$ corresponding to customer $i$, $Z$ is 
the normalization constant, $\beta_T$ is an inverse temperature 
parameter unrelated to the circuit angles, and 
$\Delta\tilde{O}(\mathcal{S}) = \max_{\mathbf{x}\in 
\mathcal{S}}\tilde{O}(\mathbf{x}) - \min_{\mathbf{x}\in 
\mathcal{S}}\tilde{O}(\mathbf{x})$. The probabilities are clipped to 
$[\epsilon/\ell_i, 1-\epsilon]$ for a chosen $\epsilon \in 
[0, 1-1/(\ell_i+1)]$ to prevent the distribution from becoming 
overly concentrated. The algorithm terminates when the total number 
of circuit evaluations exceeds $M_{\text{max}}$.

At $t=0$ the state is an equal superposition, i.e., 
$P_{il}^{(0)}=1/(\ell_i+1)$; for example, a customer with 
$\ell_i = 2$ levels is initialized to 
$\frac{1}{\sqrt{3}}(|100\rangle + |010\rangle + |001\rangle)$.
Each customer block is prepared using a sequence of RBS gates 
\cite{kerenidis2022quantum,bartschi2019dicke}, defined as:
\begin{equation}
\begin{split}
\text{RBS}_{a,b}(\theta) := & H_a \cdot 
\text{CNOT}_{a,b} \cdot R_y(\theta)_b \cdot \\
& \cdot R_y(\theta)_a \cdot \text{CNOT}_{a,b} \cdot 
H_a
\end{split}
\end{equation}
applied sequentially to pairs $(a,b) = (l, l+1)$ within each block with 
angles
\begin{equation}
\theta_{l, t}^{(i)} = \arccos\left( 
\sqrt{P_{il}^{(t)}}\prod_{j=0}^{l-1} \frac{1}{\sin\left(\theta_{j, t}^{(i)}
\right)}\right),
\end{equation}
after initializing qubit $0$ of each block with an $X$ gate.
Here, $H$ is the single-qubit Hadamard gate and $R_Y(\theta)$ is a rotation around the qubit $y$-axis with angle $\theta$.

\begin{figure}[htbp]  % or [t] for top-of-page preference, [p] for page-of-floats, etc.
    \centering
    \includegraphics[width=0.5\textwidth]{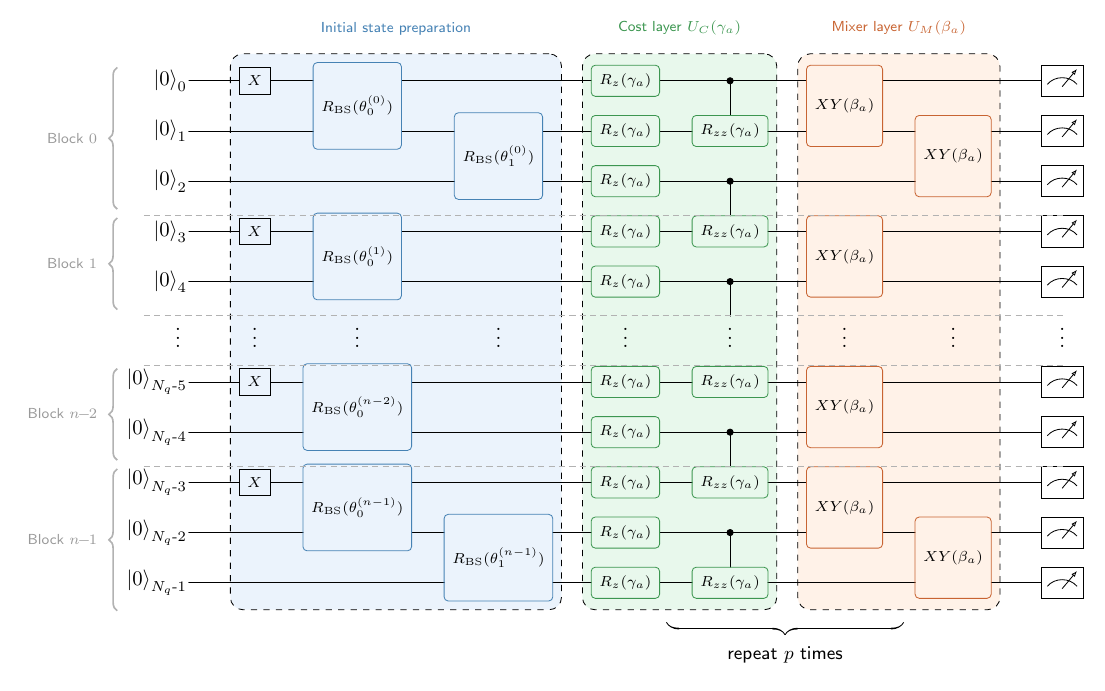}
    % Alternative widths if needed:
    % \includegraphics[width=0.95\textwidth]{figs/workflow_schematic.pdf}
    % or for exact full text width: \includegraphics[width=\linewidth]{...}
    \caption{Diagram of the quantum circuit. The one-hot encoded initial state, prepared with RBS gates, is shown in blue. The truncated time-evolved cost operator is shown in green. The one-hot constraint preserving XY mixer is shown in orange.}
    \label{fig:ansatz}
\end{figure}

\subsubsection{XY Mixer}

Each mixer layer applies the customer-wise XY gates 
$e^{-i\beta H_{\mathrm{XY}, t}^{(i)}}$, where 
$H_{\mathrm{XY}, 0}^{(i)}=\sum_{j=0}^{\ell_i-1}(X_j^{(i)}X_{j+1}^{(i)}
+Y_j^{(i)}Y_{j+1}^{(i)})$, to preserve the Hamming weight within 
each customer block. Each layer also includes parametrized single- and 
two-qubit $Z$-rotations arranged according to the truncation technique 
of Sec.~\ref{sec:truncated}.

To preserve the correspondence between QAOA and the adiabatic theorem, 
this state must be the ground state of the mixer. This adjustment is 
outlined in~\cite{bucher2026constrained} and gives the following 
circuit expression for each gate:
\begin{equation} \label{eq:wsxy}
\begin{split}
e^{-i\beta \mathcal{H}_{\text{ws-XY}}(q)} = &(R_Z(\phi_1)\otimes I)R_{XX}(-\phi_2)  \\
&\cdot R_{YY}(-\phi_2)(I\otimes R_Z(-\phi_1))
\end{split}
\end{equation}
where $\phi_1 = \operatorname{atan2}((1-2q)\sin\beta, \cos\beta)$ and 
$\phi_2 = \arcsin(2\sqrt{q(1-q)}\sin\beta)$, and the $q$ value for 
the XY mixer block acting on qubits $a$ and $b$ with $a<b$ within 
customer block $i$ is $q_{ab}^{(i)} = P_{ia}/(P_{ia}+P_{ib})$.

Together, the iteratively updated initial state and the 
warm-started XY mixer gates from Eq.~\eqref{eq:wsxy} define the 
\emph{iterative warm-started XY mixer} (IWSXY): starting from the 
equal superposition at $t=0$, the circuit is run, the probabilities 
$P_{il}^{(t)}$ are updated via Eq.~\eqref{Boltzmann}, and the 
process repeats until $M_{\text{max}}$ circuit evaluations are 
reached.

\subsubsection{Cost operator}

\label{sec:truncated}
Encoding all pairwise variable interactions, e.g., coming from $\Lambda$ in Eq.~\eqref{objective general} produces circuits with substantial depth. On noisy quantum hardware, where per-gate errors accumulate with the number of gates, this depth is prohibitive. 
Crucially, sample quality can be increased by truncating the cost operator and increasing the QAOA depth to a value beyond $p=1$, as shown for MaxCut problems~\cite{Dragoi2026}.
We reduce two-qubit gate depth while preserving essential problem structure through a truncated circuit methodology that exploits gate commutativity in the QAOA operator decomposition using a SWAP strategy \cite{Weidenfeller_2022, crooks2018performance,10.1007/978-3-031-32041-5_13,sack2024largescale}.

We apply a $k$-layer mask to the coefficients $J_{ij}$ of $H_C$ in Eq.~\eqref{eq:Hc}. Under a line SWAP strategy on the $n$ qubits, let $d(i,j)$ denote the number of SWAP layers required to bring qubits $i$ and $j$ adjacent. We retain a term $J_{ij}$ if and only if $d(i,j) \le k$, and discard it otherwise; single-qubit terms $h_i$ are always retained, since $d(i,i) = 0 \le k$ for any $k$. This yields a restructured Ising operator with a reduced number of two-qubit interactions and, consequently, reduced circuit depth. The resulting truncated Hamiltonian is then synthesized into the final circuit through hardware-aware compilation and transpilation for the target processor.

\label{sec:reordering}

To control the circuit depth when implementing the Hamiltonian, we employ a graph coloring approach based on the saturation coloring algorithm  \cite{thanh2025hamiltonianreordering}. Given a Hamiltonian $H = \sum_j H_j$, we construct an overlap graph $G_{\text{overlap}} = (V, E)$ where each vertex represents a Hamiltonian  term $H_j$, and an edge $(j,k) \in E$ exists if and only if $H_j$ and $H_k$ act non-trivially on at least one shared qubit. The algorithm proceeds greedily by iteratively selecting the uncolored vertex with the highest saturation—defined as the number of distinct colors assigned to its neighbors—and assigning it the smallest available color not used by any neighbor. This process continues until all vertices are colored.  Terms assigned the same color commute and can be executed simultaneously, thereby minimizing circuit depth. The algorithm has time complexity  $O(|V|^2)$ and typically produces a coloring using $O(\Delta)$ colors,  where $\Delta$ is the maximum degree of $G_{\text{overlap}}$.

\subsection{Setting QAOA Angles} \label{sec:variational_training}

We optimize the QAOA angles through a classical-quantum loop: COBYLA~\cite{Powell1994,2020SciPy-NMeth} updates the angles to minimize an objective computed from samples drawn from $\ket{\psi(\beta, \gamma)}$. We evaluate each sample directly using the penalized cost function rather than constructing Pauli decompositions, avoiding the need for slack variables in the Hamiltonian representation.

We initialize QAOA angles with a linear ramp \cite{Montanez-Barrera2025}. For a circuit with $p$ layers, the parameters are:
\begin{equation}
\gamma_i = \frac{i\Delta\gamma}{p}, \quad \beta_i = \Delta\beta\left(1-\frac{i}{p}\right), \quad \text{for } i=1,\ldots,p
\label{eq:ramp}
\end{equation}
where $\Delta\gamma$ and $\Delta\beta$ control the ramp range. This follows the adiabatic evolution perspective of QAOA~\cite{farhi2014quantum}: $\beta$ decreases linearly from maximum to zero (decreasing mixer strength) while $\gamma$ increases linearly from zero (increasing problem Hamiltonian strength).

The linear ramp encodes adiabatic intuition directly into parameter initialization and reduces the hyperparameter search from $2p$ parameters to just two scalars $(\Delta\gamma, \Delta\beta)$. We perform a coarse grid search over $(\Delta\gamma, \Delta\beta)$ to identify promising regions, we then refine $\Delta\beta$ and $\Delta\gamma$ with a gradient-based or gradient-free optimization~\cite{guo2026setting}.

Training uses the MPS simulator \cite{Rudolph2023} on small instances ($n=10$ customers, $n_{\text{qubits}}=30$ qubits) with bond dimension $\chi=64$, sufficient for truncated cost layers at $k=1$. Applying this procedure yields $\Delta\gamma=0.6$ and $\Delta\beta=0.3$ as the coarse-grid-search values used throughout.

We use the optimal parameters from the smaller circuits as a warm start for a short variational training of the larger circuit. This transfer is justified by the locality of fixed-$p$ QAOA: each layer of the cost and mixer unitaries only entangles qubits within a bounded neighborhood set by $p$ and the truncated cost operator. The circuit's action is thus essentially local~\cite{Sureshbabu2023ParameterSI} and largely insensitive to the total problem size. As a result, at fixed $p$ the optimal angles concentrate around similar values across instances of varying size drawn from the same distribution~\cite{brandao2018fixed,montanez2024transfer}, making it reasonable to transfer angles from a small to a large instance.

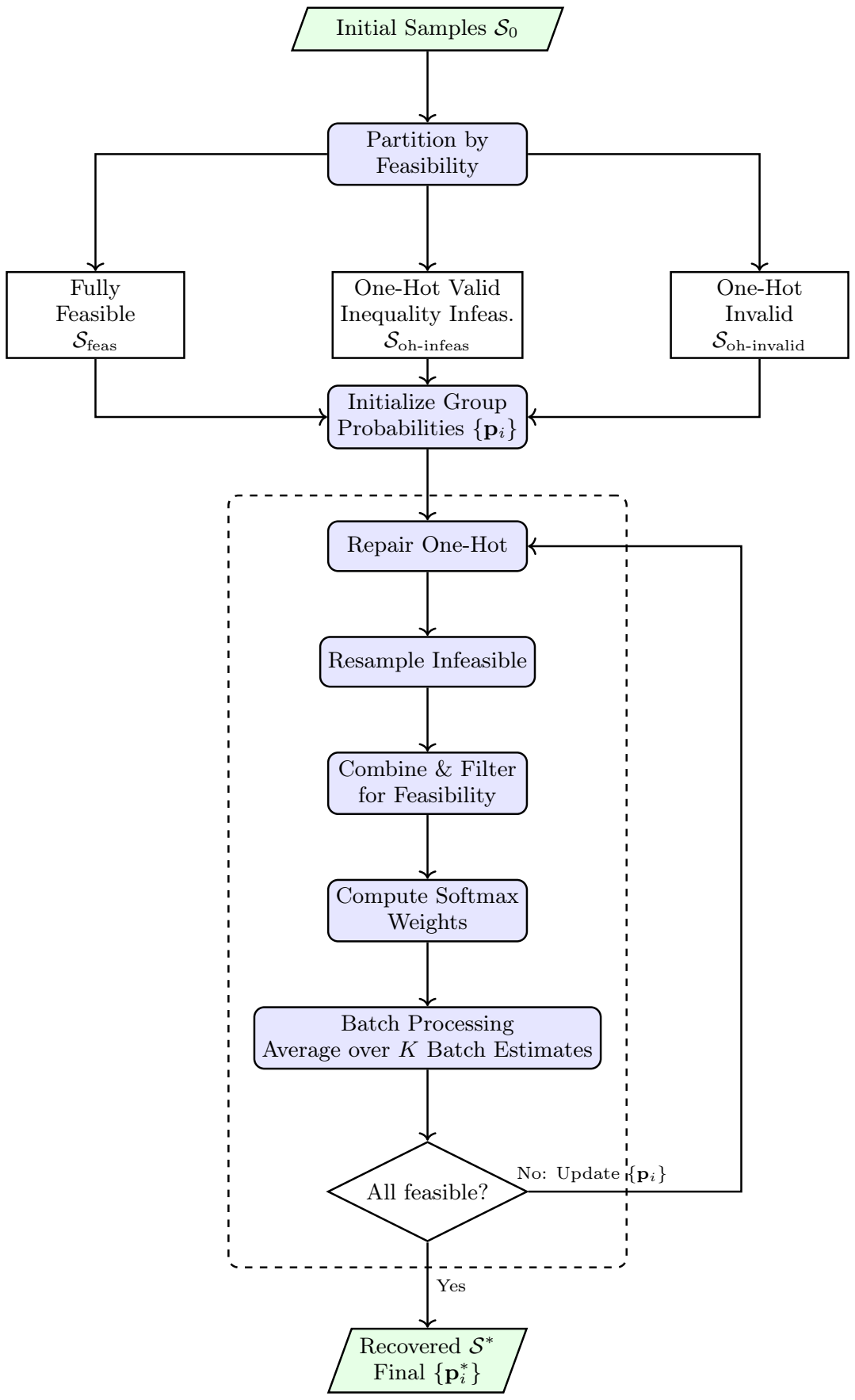
\begin{figure}[htbp]
\centering
\resizebox{0.4\textwidth}{!}{
\begin{tikzpicture}
    [
    node distance=1cm,
    box/.style={rectangle, draw, thick, minimum width=2.5cm, minimum height=0.7cm, align=center, font=\small},
    decision/.style={diamond, draw, thick, minimum width=2.2cm, minimum height=0.9cm, align=center, aspect=2, font=\small},
    process/.style={rectangle, draw, thick, rounded corners, minimum width=2.8cm, minimum height=0.7cm, align=center, fill=blue!10, font=\small},
    data/.style={trapezium, trapezium left angle=70, trapezium right angle=110, draw, thick, minimum width=2.3cm, minimum height=0.6cm, align=center, fill=green!10, font=\small},
    arrow/.style={->, thick},
    label/.style={font=\scriptsize}
]

% Input
\node[data] (input) {Initial Samples $\mathcal{S}_0$};
\node[process, below=1cm of input] (partition) {Partition by\\Feasibility};
\node[box, below left=1.2cm and 2cm of partition] (feas) {Fully\\Feasible\\$\mathcal{S}_{\text{feas}}$};
\node[box, below=1.2cm of partition] (ohinfeas) {One-Hot Valid\\Inequality Infeas.\\$\mathcal{S}_{\text{oh-infeas}}$};
\node[box, below right=1.2cm and 2cm of partition] (ohinvalid) {One-Hot\\Invalid\\$\mathcal{S}_{\text{oh-invalid}}$};
\node[process, below=2.8cm of partition] (initprob) {Initialize Group\\Probabilities $\{\mathbf{p}_i\}$};
\node[process, below=1cm of initprob] (repair) {Repair One-Hot}; %\\via FixOneHot};
\node[process, below=0.9cm of repair] (resample) {Resample Infeasible}; %\\via ResampleSample};
\node[process, below=0.9cm of resample] (combine) {Combine \& Filter\\for Feasibility};
\node[process, below=0.9cm of combine] (weights) {Compute Softmax\\Weights};
\node[process, below=0.9cm of weights] (batch) {Batch Processing\\Average over $K$ Batch Estimates};
\node[decision, below=1cm of batch] (converge) {All feasible?}; %{Converged?\\$\Delta<\epsilon$};
\node[data, below=1.2cm of converge] (output) {Recovered $\mathcal{S}^*$\\Final $\{\mathbf{p}_i^*\}$};

% Arrows
\draw[arrow] (input) -- (partition);
\draw[arrow] (partition) -| (feas);
\draw[arrow] (partition) -- (ohinfeas);
\draw[arrow] (partition) -| (ohinvalid);
\draw[arrow] (feas) |- (initprob);
\draw[arrow] (ohinfeas) -- (initprob);
\draw[arrow] (ohinvalid) |- (initprob);
\draw[arrow] (initprob) -- (repair);
\draw[arrow] (repair) -- (resample);
\draw[arrow] (resample) -- (combine);
\draw[arrow] (combine) -- (weights);
\draw[arrow] (weights) -- (batch);
\draw[arrow] (batch) -- (converge);
\draw[arrow] (converge) -- node[right, label] {Yes} (output);
\draw[arrow] (converge.east) -- node[above, label, pos=0.3] {No: Update $\{\mathbf{p}_i\}$} ++(3,0) |- (repair.east);

\begin{scope}[on background layer]
\node[draw, thick, dashed, rounded corners, fit=(repair)(resample)(combine)(weights)(batch)(converge), inner sep=0.35cm, label={[font=\small\bfseries]above:Iterative Refinement Loop}] {};
\end{scope}
\end{tikzpicture}
}
\caption{Flow chart of the Self-Consistent Recovery post-processing. The algorithm iteratively refines group probabilities by repairing infeasible samples and updating probability estimates based on objective-weighted feasible solutions until convergence.}
\label{fig:scr_schematic}
\end{figure}

\subsection{Self-consistent recovery} \label{sec:scr}

Hardware samples may require post-processing to recover feasible solutions while preserving objective quality. Since quantum hardware samples are noisy in the pre-fault-tolerant era, we propose the \textit{Self-Consistent Recovery} (SCR) algorithm to repair infeasible bitstrings by leveraging the problem's one-hot and inequality constraints, building on ideas from Ref.~\cite{robledo2025chemistry}. Fig.~\ref{fig:scr_schematic} summarizes the algorithm's workflow, which we describe in detail below.

\emph{Setup.} Raw samples $\mathcal{S}_0$ are classified into three categories: fully feasible ($\mathcal{S}_{\text{feas}}$), one-hot valid but inequality infeasible ($\mathcal{S}_{\text{oh-infeas}}$), and one-hot invalid ($\mathcal{S}_{\text{oh-invalid}}$). For each customer $i$, the algorithm maintains a probability vector $\mathbf{p}_i \in [0,1]^{\ell_i+1}$, where $p_{i,j}$ is the estimated likelihood of assigning credit level $j$ to customer $i$. These vectors are initialized from $\mathcal{S}_{\text{feas}}$ and refined at each iteration.

\emph{Repair.} Samples in $\mathcal{S}_{\text{oh-invalid}}$ are 
repaired by flipping bits according to a modified ReLU weight function 
$w(d;\,\delta,h)$, which deweights the flip probability when the 
deviation of a bit from its estimated probability is small:
\[
w(d;\,\delta,h) = \begin{cases} \delta \cdot \dfrac{d}{h} & d \leq h \\[4pt] 
\delta + (1-\delta)\cdot\dfrac{d-h}{1-h} & d > h \end{cases}
\]
where $d = |x_{ij} - p_{i,j}|$ is the deviation of bit $x_{ij}$ from 
its estimated probability, $h = 1/(\ell_i+1)$ is the location of the 
corner of the modified ReLU, and $\delta = 0.01$ is the value of $w$ 
at the corner. Samples in $\mathcal{S}_{\text{oh-infeas}}$ are replaced 
by drawing fresh bitstrings from the normalized probabilities 
$\mathbf{p}_i/\|\mathbf{p}_i\|_1$.

\emph{Probability update.} After each repair step, $\mathbf{p}_i$ is updated using only feasible samples, weighted by solution quality via softmax:
\[
w_k = \frac{e^{\,\tilde{O}(\mathbf{x}_{\min}) - \tilde{O}(\mathbf{x}_k)}}{\sum_{k'} e^{\,\tilde{O}(\mathbf{x}_{\min}) - \tilde{O}(\mathbf{x}_{k'})}}
\]
To reduce variance, samples are split into $K$ batches and the resulting probability estimates are averaged:
\[
\mathbf{p}_i^{\text{new}} = \frac{1}{K}\sum_{l=1}^{K} \frac{\sum_{\mathbf{x} \in \mathcal{B}_l} w_{\mathbf{x}}\cdot \mathbf{x}_{i}}{\sum_{\mathbf{x} \in \mathcal{B}_l} w_{\mathbf{x}}}
\]

\textit{Convergence.} Self-consistent recovery iterates until all samples are feasible or $T$ iterations are reached. It is self-consistent because $p_i$ guides the repair, and the repaired samples update $p_i$, forming a feedback loop that converges to a fixed point. In practice, SCR is applied either directly to raw samples or to samples obtained after running IWSXY, as evaluated in Sec.~\ref{sec:complete_pipeline}.

\section{Results}
\label{sec:Results}

First, we validate each component of the pipeline, i.e., Sec.~\ref{sec:2q_depth}-\ref{sec:iwsxy_results}. Each step fixes a design decision that is carried forward into the next.  Sec.~\ref{sec:2q_depth} confirms that Hamiltonian truncation, saturation reordering, and fractional gates keep two-qubit depth near-constant as the problem grows, establishing that the circuit is executable on hardware. Sec.~\ref{sec:lambdaSelection} fixes the unbalanced-penalization coefficients. Sec.~\ref{sec:unbalanced_vs_hinge} uses those coefficients to compare unbalanced penalization against the hinge-loss baseline. Sec.~\ref{sec:iwsxy_results} tunes the iterative warm-started XY mixer's hyperparameters. Finally, Sec.~\ref{sec:complete_pipeline} brings all validated components together and evaluates the complete pipeline on IBM Heron hardware.

\subsection{Effect of circuit optimization techniques on two-qubit depth} \label{sec:2q_depth}

\begin{table}[ht]
    \centering
    \caption{Mean and standard deviation of the two-qubit gate depth over ten 
             compilations, targeting the \texttt{ibm\_fez} connectivity. 
             A single problem instance is used per problem size.}
    \label{tab:2q_depth_physical}
    \resizebox{0.5\textwidth}{!}{
    \begin{tabular}{lcccccccc}
        \toprule
        $n$ & No Opt & T & R & F & TR & TF & RF & TRF \\
        \midrule
        10 & $492 \pm 50$ & $76$ & $519 \pm 34$ & $469 \pm 32$
           & $26 \pm 3$   & $60$ & $484 \pm 26$ & $22 \pm 1$  \\
        20 & $1320 \pm 107$ & $146$ & $1748 \pm 99$ & $1081 \pm 131$
           & $27 \pm 2$     & $115$ & $1757 \pm 70$ & $24 \pm 3$  \\
        30 & $2093 \pm 202$ & $216$ & $3845 \pm 136$ & $2222 \pm 209$
           & $32 \pm 1$     & $170$ & $3763 \pm 108$ & $28 \pm 1$  \\
        40 & $3880 \pm 295$ & $286$ & $6645 \pm 157$ & $3291 \pm 288$
           & $32 \pm 2$     & $225$ & $6456 \pm 144$ & $30 \pm 2$  \\
        \bottomrule
    \end{tabular}
    }
\end{table}

We evaluate the effect of Hamiltonian truncation (T) from Sec.~\ref{sec:truncated}, saturation
reordering (R) from Sec.~\ref{sec:reordering}, and fractional gates (F), introduced in Appendix~\ref{app:fractional} on the two-qubit gate depth.  We compile each configuration ten times for $n \in \{10,20,30,40\}$ customers using the heavy-hex qubit topology of \texttt{ibm\_fez} and all-to-all connectivity with $k=1$ SWAP layers and $p=1$ QAOA layers. Tab.~\ref{tab:2q_depth_physical}
summarizes the results for the hardware-targeted compilation, where \textit{No Opt} denotes the baseline with none of the optimizations (T, R or F) applied. The combination TRF achieves
near-constant two-qubit gate depth, consistent with the
$\mathcal{O}(k)$ theoretical prediction from Appendix~\ref{app:complexity}; truncation is the single most
impactful technique, reducing the overhead relative to the all-to-all
setting from ${\sim}9.5\times$ (no optimization) to ${\sim}1.9\times$
at $n=40$. A detailed breakdown of each technique and all-to-all
compilation results is given in Appendix~\ref{app:2q_depth}.

\subsection{Penalty Coefficient Selection}
\label{sec:lambdaSelection}

The performance of the unbalanced penalization depends on the penalties $\bm\lambda$. Tuning the penalty coefficient $\lambda$ presents a significant challenge~\cite{alessandroni2025alleviating, ferrari2026feasibility,Montanez-Barrera2025, 10.1145/3292500.3330701,Bergstra2011AlgorithmsFH}. 
To set their values we minimize $\langle H_C\rangle$.
This expectation value is taken over the state in Eq.~\eqref{eq:qaoa_state} at iteration $t=0$ and computed with an MPS.
Here, $\bm\lambda=[[\lambda_1^{\mathrm{LE}},\lambda_2^{\mathrm{LE}}],[\lambda_1^{\mathrm{GE}},\lambda_2^{\mathrm{GE}}]]$ is optimized in an outer-loop with Nelder-Mead.
In an inner-loop we optimize the QAOA angles $\bm\beta$, $\bm\gamma$ for the set values of $\bm\lambda$ with COBYLA.
We refer to this optimization as the bilevel Nelder-Mead.

\subsection{Unbalanced Penalization versus Hinge Loss}
\label{sec:unbalanced_vs_hinge}

To compare the unbalanced penalization of Sec.~\ref{sec:unbalanced} against the hinge loss of Sec.~\ref{sec:cost_func}, we instantiate the credit line optimization problem of Sec.~\ref{sec:problem} with 30 customers (90 qubits) and construct two cost Hamiltonians that differ only in how the budget and minimum-return inequality constraints are encoded, i.e., Eqs. (\ref{cost constraint}) and (\ref{return constraint}), respectively.

The $\bm\lambda$ optimization of Sec.~\ref{sec:lambdaSelection} is done here directly at $n=30$ customers and yields  $\lambda=[[244.26,1221.28],[392.38,1961.90]]$, used throughout this comparison only. 
Selecting informed values for $\lambda$ is essential, as overly small unbalanced penalization coefficients render the encoding artificially weak.

We evaluate each independent optimization trial, hereafter referred to as a run, using three quantities: the approximation ratio (AR), the feasibility rate, and a two-sample Mann-Whitney $U$ test \cite{mann1947test} for pairwise comparisons between groups of runs, for example hinge loss versus unbalanced penalization, or two different initialization strategies for the QAOA angles. The AR is normalized so that $\mathrm{AR} \geq 1$ always, with $\mathrm{AR}=1$ corresponding to the CPLEX optimum. We use the Mann-Whitney test rather than a standard $t$-test to avoid assuming normality, which is critical given our small sample sizes. Complete definitions and the justification for this statistical test are given in Appendix~\ref{app:metrics}.

\begin{figure*}[htbp]
  \centering
  \includegraphics[width=\textwidth, trim=0 0 0 60, clip]{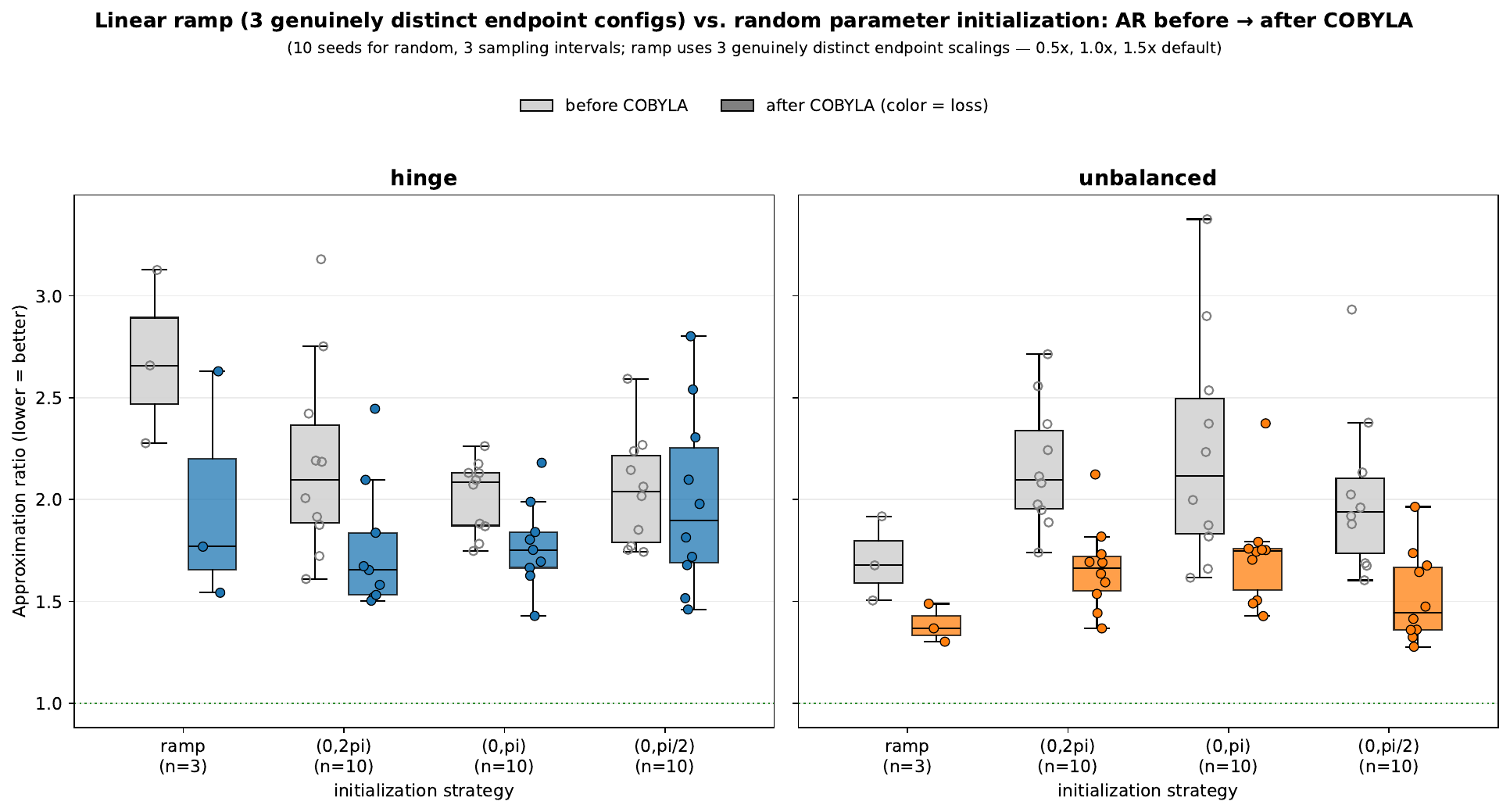}
  \caption{Approximation ratio for the $n=30$ customer instance (90 qubits),  evaluated on the MPS, before (gray) and after  (colored) 20 iterations of COBYLA. The AR is computed the $\mathrm{CVaR}_{0.2}$ on 8,192 shots. The left and right panels show the hinge loss and unbalanced penalization, respectively. The linear ramp shows three COBYLA optimizations initialized from $(\Delta\gamma,\Delta\beta)$ values of $(0.3, 0.15)$, $(0.6, 0.3)$, and $(0.9, 0.45)$. For the random point initialization, we draw 10 initial points per interval.  Lower AR values are better; the dotted line marks the CPLEX optimum ($\mathrm{AR}=1$). Each dot corresponds to a COBYLA optimization. The box shows the interquartile range (IQR, i.e., the range between the 25th and 75th percentile of the AR values), with the median shown as the middle line.}
\label{fig:ramp-vs-random}
\end{figure*}

For each Hamiltonian, we consider two initialization strategies for the QAOA variational angles: a linear-ramp schedule and random values drawn independently from one of three intervals, $(0, 2\pi)$, $(0, \pi)$, and $(0, \pi/2)$, with 10 independent seeds per interval. We optimize all configurations using COBYLA (20 iterations) under the same $\mathrm{CVaR}_{0.2}$ objective described in Sec.~\ref{sec:cost_func} for both encodings (hinge loss and the unbalanced penalization). The required samples are drawn from an MPS. We evaluate each setup by sampling 8,192 shots from both before and after optimization. As shown in Fig.~\ref{fig:ramp-vs-random}, COBYLA improves the approximation ratio for both initialization approaches. The post-optimization distributions for unbalanced penalization are visibly tighter than those for hinge loss, which exhibits a wider spread.

\begin{table}[htbp]
  \centering
  \caption{Mean feasible AR per run, pooled over seeds and initialization strategies.}
  \label{tab:summary}
  \begin{tabular}{lcc}
    \toprule
     & Hinge loss & Unbalanced \\  & & Penalization \\
    \midrule
    Mean AR (best feasible per run) & 1.845 & 1.628 \\
    Std.\ dev.\ of AR              & 0.343 & 0.245 \\
    Runs with zero feasible solutions & 2 / 33 & 0 / 33 \\
    \bottomrule
  \end{tabular}
\end{table}

To compare the unbalanced penalization with the hinge loss, we first compute for each of the 33 COBYLA optimizations the AR of the best feasible sample out of the $20\times 8,192$ samples taken during the 20 iterations of COBYLA. We report in Tab.~\ref{tab:summary} the mean and standard deviation of this Best AR averaged over the 33 COBYLA optimizations.
Unbalanced penalization outperforms the hinge-loss baseline on every criterion examined: a lower mean AR (1.628 versus 1.845), a smaller standard deviation (0.245 versus 0.343), and zero runs with no feasible solution, compared to two such failures out of 33 runs for hinge loss. These two hinge failures are excluded from the reported mean and standard deviation; including them as worst-case outcomes would widen the gap further.

\subsection{Iterative warm-started XY mixer} \label{sec:iwsxy_results}

With the constraint encoding and its coefficients fixed, we turn to the iterative warm-started XY mixer and tune its two hyperparameters $\beta_T$ and $\epsilon$, see Sec.~\ref{sec:initial_state}. A grid search over the inverse temperature $\beta_T$ and the regularization parameter $\epsilon$ is done on problem instances with 60, 90, and  120 qubits. We select the combination that yields the lowest-cost bitstring across all iterations.

To prevent the exponent of the Boltzmann weights from almost 
vanishing because of the more heavily penalized samples, Eq.~\eqref{Boltzmann} is modified to employ, instead of 
$\Delta\tilde{O}(\mathcal{S}^{(t)}) = \max_{\mathbf{x}\in \mathcal{S}}\tilde{O}(\mathbf{x}) - \min_{\mathbf{x}\in \mathcal{S}}\tilde{O}(\mathbf{x})$,
$$\left| \min\left\{\lambda, \max_{\mathbf{x}\in \mathcal{S}}\tilde{O}(\mathbf{x})\right\} - \min_{\mathbf{x}\in \mathcal{S}}\tilde{O}(\mathbf{x}) \right|,$$
with $$\lambda = \sum_{i=0}^{n-1} \sum_{k=0}^{n-1} \left(b_i \sum_{j=0}^{\ell_i} j \right) |\Lambda_{ik}|
    \left(b_k \sum_{l=0}^{\ell_k} l \right) $$
    
The penalized samples are still considered because of the clamping of the probabilities induced by $\epsilon$. We apply this modified normalization in all subsequent experiments.

\begin{figure*}[htb!]
\includegraphics[width=\linewidth]{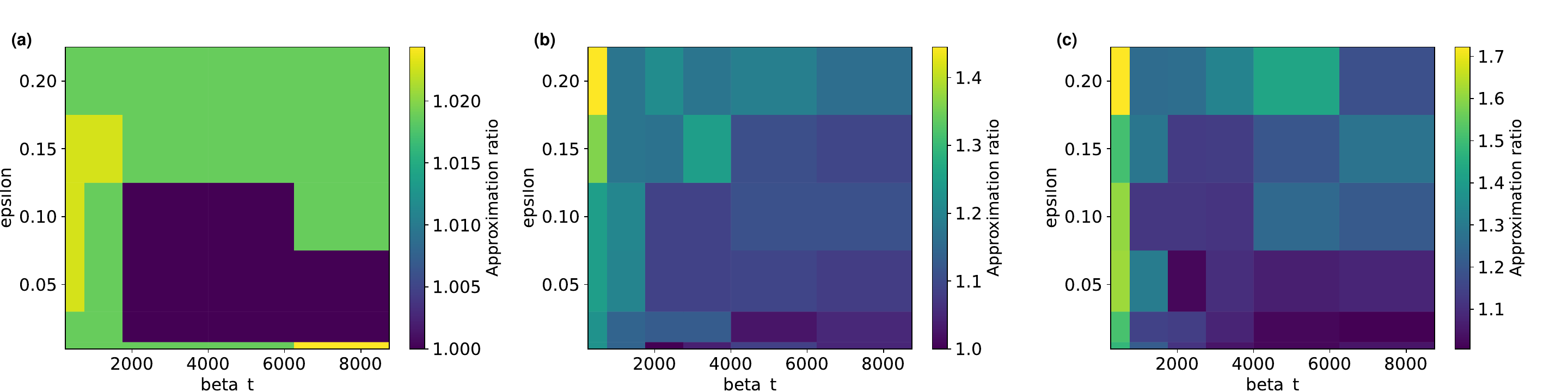} 
\caption{AR of the quantum solutions obtained with the iterative warm-started XY mixer across 20 iterations run on the MPS for each $\epsilon$ and $\beta_T$ for (a) 20 customers, (b) 30 customers and (c) 40 customers.}
\label{fig:iwsxy_ar}
\end{figure*}

The ARs for each combination of $\epsilon \in \{0.005, 0.01, 0.05, 0.1, 0.15, 0.2\}$ and 
$\beta_T \in \{500, 1000, 2500, 3000, 5000, 7500\}$ are shown in Fig.~\ref{fig:iwsxy_ar}. The results indicate that 
$\beta_T = 5000$ and $\epsilon = 0.01$ consistently yield near-optimal 
results across the tested problem sizes.

\subsection{Complete pipeline} \label{sec:complete_pipeline}

We now bring together the components validated independently above. Sec.~\ref{sec:2q_depth} showed how to keep the circuit shallow, Secs.~\ref{sec:lambdaSelection} and~\ref{sec:unbalanced_vs_hinge} fixed and validated the constraint encoding, and Sec.~\ref{sec:iwsxy_results} tuned the $\beta_T$ and $\epsilon$ hyperparameters. We now combine all three into the complete pipeline. We evaluated the complete pipeline on instances with $n \in \{20,30,40\}$ customers, i.e., $n_{\text{qubits}} \in \{60,90,120\}$, using $p=3$ QAOA layers and $k=1$ SWAP layers, with parameter transfer from a smaller instance with $n_{\text{small}} = 10$, i.e., 30 qubits.

The smaller instance was optimized on a simulator using at most 150 COBYLA iterations, a CVaR level of $20\%$, and a linear-ramp initialization. The resulting parameters were then used to initialize a shorter optimization, i.e., 30 iterations of COBYLA on IBM Heron processors for each larger instance.

The circuits were transpiled using the Qiskit preset pass manager at optimization level 3 \cite{JavadiAbhari2024QuantumCW}, targeting the native gate set of the backend with fractional gates enabled. We use dynamical decoupling (DD) \cite{PhysRevLett.121.220502,PhysRevApplied.20.064027} with the XX sequence for error suppression. We execute circuits representing 20, 30, and 40 customers using 60, 90, and 120 qubits, respectively, on the hardware. 
These circuits are characterized by total gate counts up to 6790 and resulting circuit depths up to 146.

In what follows we compare results with and without the SCR of Sec.~\ref{sec:scr} after doing either $t=0$ or $t=20$ iterations of the warm-start. The $t=0$ case corresponds to a non-iterative QAOA with an $XY$ mixer.

\subsubsection{Hinge loss}

First, we study the hinge loss with samples drawn from \texttt{ibm\_aachen}.
The samples without SCR degrade rapidly as the problem size increases, see Tab. ~\ref{tab:ar_pipeline_hinge}. Crucially, both the SCR classical post-processing and the iterative warm-start significantly improve solution quality even when considered alone. While the iterative warm-started $XY$ mixer alone is competitive for the smaller instances, its effectiveness decreases for $n = 40$. Applying both methods jointly, i.e., $20$ iterations of the warm-start followed by the SCR, yields the best AR producing solutions within $5\%$ of the CPLEX optimum for all tested instance sizes, see Tab.~\ref{tab:ar_pipeline_hinge}. 
At $n=40$, the AR of the best sampled solution at $t=0$ iterations without SCR is almost an order of magnitude worse than the best AR at $t=20$ iterations with SCR.

The feasibility rate of samples from the $t=0$ iteration falls sharply from $6.27\%$ at $n=20$ customers to $0.003\%$ at $n=40$, see Tab.~\ref{tab:ar_pipeline_hinge}

\begin{table}[t]
  \centering
  \caption{Best AR with and without SCR, and pre-SCR feasible sample proportion after $t=0$ and $20$ iterations of the warm-start with hinge-loss.}
  \label{tab:ar_pipeline_hinge}
  \begin{tabular}{c cccc cc}
    \toprule
    & \multicolumn{4}{c}{Best AR} 
    & \multicolumn{2}{c}{Feasible proportion} \\
    \cmidrule(lr){2-5}\cmidrule(lr){6-7}
    & \multicolumn{2}{c}{$t=0$} 
    & \multicolumn{2}{c}{$t=20$}
    & $t=0$ & $t=20$ \\
    \cmidrule(lr){2-3}\cmidrule(lr){4-5}
    $n$ & No SCR & SCR & No SCR & SCR &  &  \\
    \midrule
    20 & 1.29 & 1.00 & 1.00 & 1.00 
       & $6.27\times10^{-2}$ & $6.04\times10^{-2}$ \\
    30 & 3.00 & 1.08 & 1.05 & 1.01 
       & $6.40\times10^{-3}$ & $7.51\times10^{-3}$ \\
    40 & 9.96 & 1.21 & 3.86 & 1.05 
       & $3.05\times10^{-5}$ & $4.27\times10^{-5}$ \\
    \bottomrule
  \end{tabular}
\end{table}

\begin{figure*}[htb!]

\includegraphics[width=\linewidth]{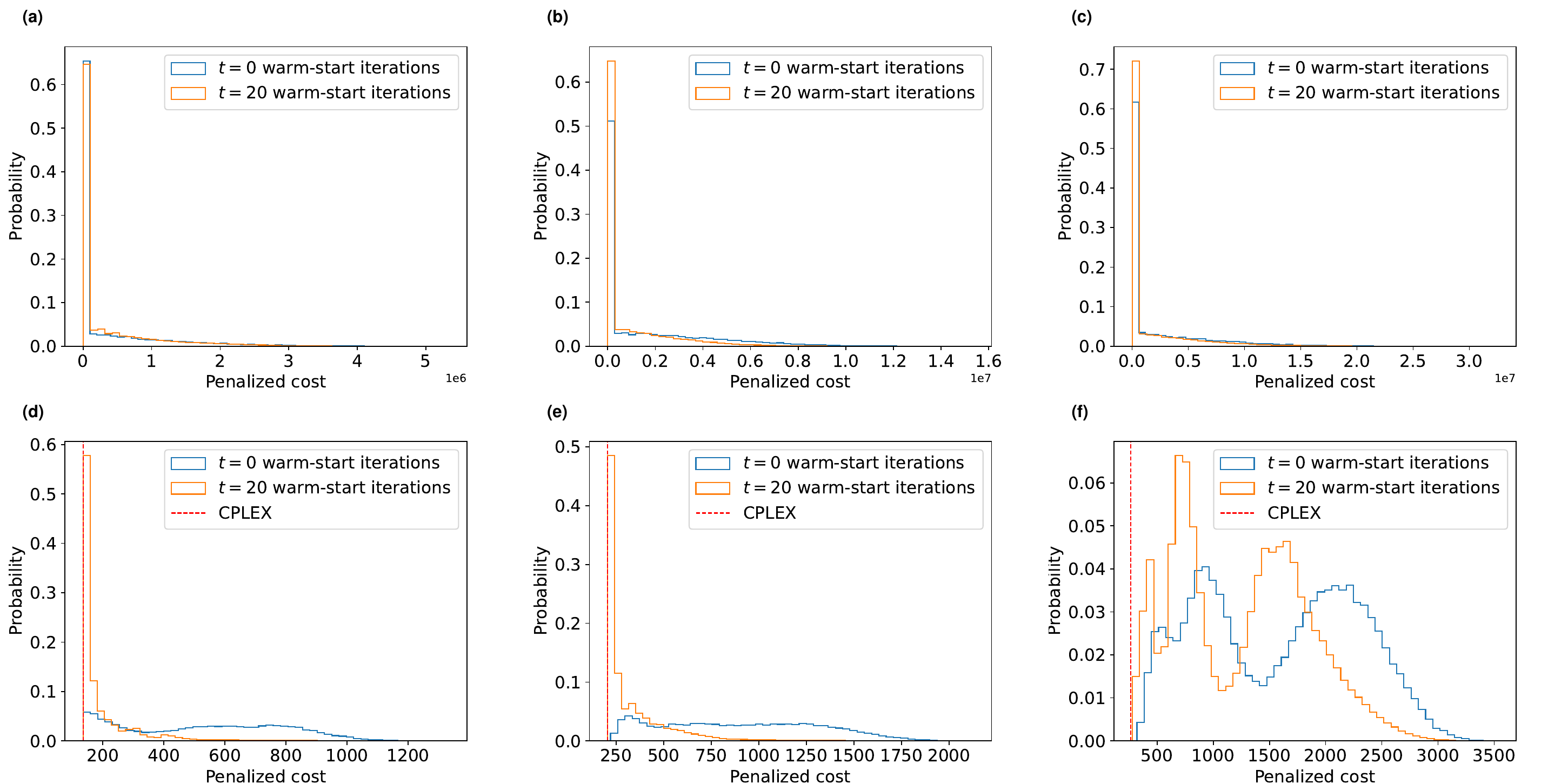} 

\caption{Probabilities of cost values with hinge loss comparing the samples of iteration $t=0$ of the warm-start against the samples across the $20$ iterations with $2^{15} = 32768$ samples per iteration. The top row shows samples without SCR for (a) 20 customers, (b) 30 customers and (c) 40 customers. The bottom row displays the samples after SCR for (d) 20, (e) 30 and (f) 40 customers.}
\label{fig:hinge_samples}
\end{figure*}

Fig.~\ref{fig:hinge_samples} shows the effect of the SCR on the cost values defined in Sec.~\ref{sec:cost_func}. Without the SCR the distributions have long tails of infeasible samples.
Additionally, across all tested problem sizes, the iterative warm-started XY mixer tends to yield better cost values with higher probability, regardless of whether SCR is applied afterwards — except for $n = 20$ without SCR, where the results are comparable.

\begin{figure*}[htb!]

\includegraphics[width=1.06\linewidth]{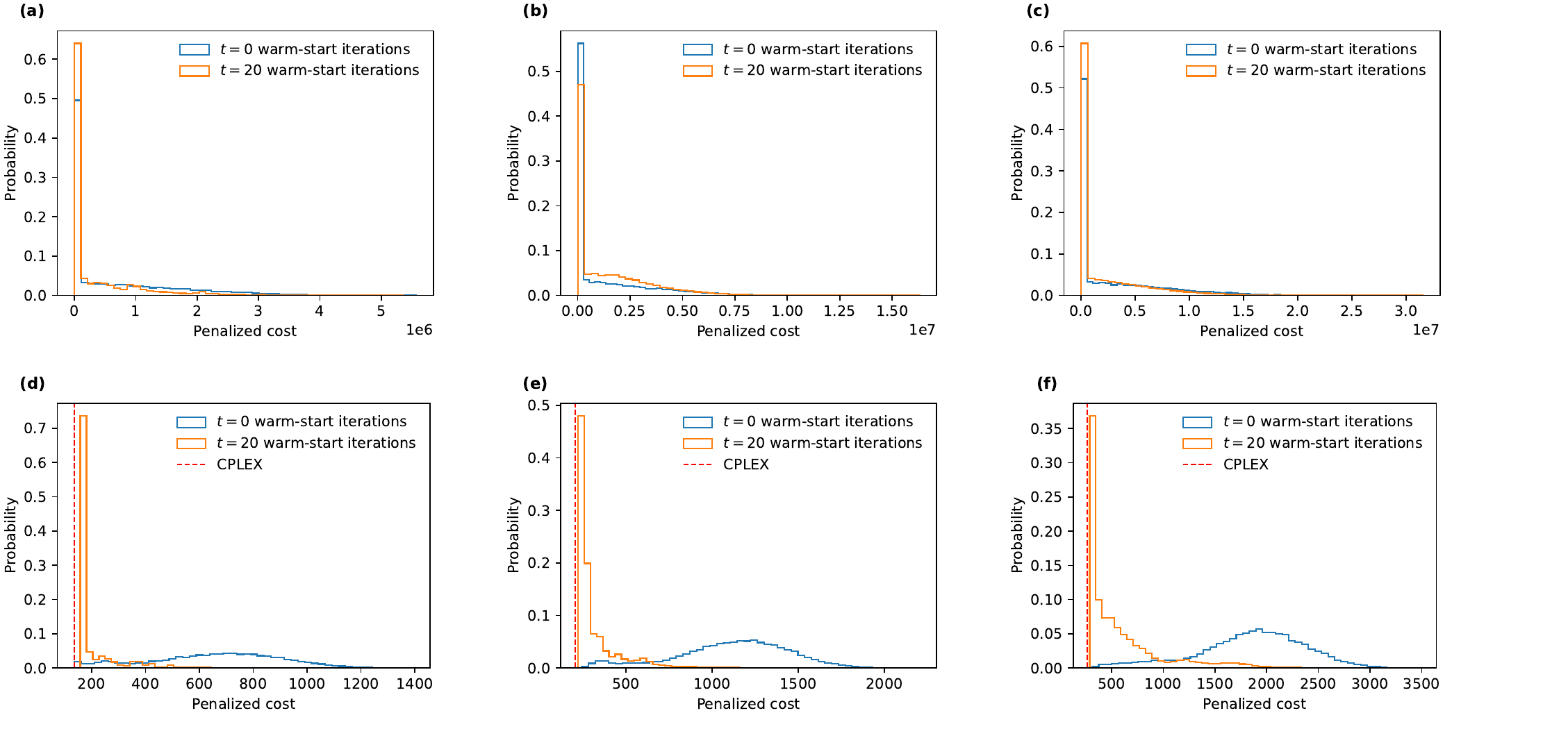} 
\caption{Probabilities of cost values for the unbalanced-penalization encoding, comparing the samples of iteration $t=0$ of the warm-start against the samples across the $20$ iterations with $2^{15} = 32768$ samples per iteration. The top row shows samples without SCR for (a) 20 customers, (b) 30 customers and (c) 40 customers. The bottom row displays the samples after SCR for (d) 20, (e) 30 and (f) 40 customers.}
\label{fig:raw_samples_unbal}

\end{figure*}

\subsubsection{Unbalanced penalization}
We repeat the comparison of the previous section for the unbalanced-penalization encoding of Sec.~\ref{sec:unbalanced_vs_hinge}; the normalized best objective values are given in Tab.~\ref{tab:ar_pipeline_unbalanced}. Since the goal here is pipeline scalability rather than encoding comparison, $\lambda$ is transferred linearly rather than re-optimized as before. Here, we used \texttt{ibm\_marrakesh}. The penalty multipliers $\lambda$ for $n \in \{20, 30, 40\}$ were set by a transfer from the $n=10$ reference instance following a linear rescaling of the reference-instance multipliers, i.e., $\lambda(n) = (n/10) \cdot \lambda(10)$. The raw samples again degrade as the problem size increases, from 1.33$\times$ the optimum at $n = 20$ to 2.39$\times$ at $n = 40$, see Tab.~\ref{tab:ar_pipeline_unbalanced}. This degradation is similar for the hinge-loss case, though somewhat less severe at $n = 40$ (2.39$\times$ here versus 9.96$\times$ for hinge loss, Tab.~\ref{tab:ar_pipeline_hinge}). We attribute this to the fact that the unbalanced penalization includes the constraints in $H_C$ rather than relying solely on the SCR to fix violations. We observe a notable difference with the hinge-loss approach. At $n = 20$ and $n = 30$, SCR applied directly to the samples without iterations, i.e., $t=0$, reaches the CPLEX optimum (AR = 1). This is better than when $20$ iterations of the warm-start are done, which trails with ARs of 1.16 and 1.08 for $n=20$ and $30$, respectively. This behavior reverses only at $n = 40$, where applying the SCR to 20 iterations of the warm-start outperforms applying SCR to iteration $t=0$, see Tab.~\ref{tab:ar_pipeline_unbalanced}.

\begin{table}[t]
  \centering
  \caption{Best AR with and without SCR after $t=0$ and $20$ iterations of the warm-start with unbalanced penalization.}
  \label{tab:ar_pipeline_unbalanced}
  \begin{tabular}{c cccc}
    \toprule
    & \multicolumn{4}{c}{Best AR} \\
    \cmidrule(lr){2-5} 
    & \multicolumn{2}{c}{$t=0$} 
    & \multicolumn{2}{c}{$t=20$} \\
    \cmidrule(lr){2-3} \cmidrule(lr){4-5}
    $n$ & No SCR & SCR & No SCR & SCR \\
    \midrule
        20 & 1.33 & 1.00 & 1.22 & 1.16 \\
        30 & 1.77 & 1.00 & 1.23 & 1.08 \\
        40 & 2.39 & 1.13 & 1.21 & 1.09 \\
    \bottomrule
  \end{tabular}
\end{table}

Fig.~\ref{fig:raw_samples_unbal} shows the effect of SCR on the cost values under unbalanced penalization. As in the hinge-loss case, recovery enforces feasibility and shifts the cost distribution to lower values; compare the panels in Fig.~\ref{fig:raw_samples_unbal}. Although Tab.~\ref{tab:ar_pipeline_unbalanced} indicates that SCR achieves the single best extreme value for $n=20$ and $n=30$, the distributions in Fig.~\ref{fig:raw_samples_unbal} reveal that combining IWSXY with SCR yields a distribution with a sharp peak close to the optimum solution. Unlike the hinge-loss case, however, this combined advantage is less pronounced at smaller system sizes, where the recovered warm-started distribution is comparable to the unmodified circuit, and only at $n=40$ does the warm-started variant show a clear, definitive advantage after recovery.

\section{Conclusions} \label{sec:conclusions}

We have presented a quantum-classical pipeline for credit line optimization, combining constraint-preserving quantum circuits, QAOA angle transfer, and problem-informed post-processing. Across all tested problem sizes, the full pipeline consistently finds solutions within $5\%$ of the classical optimum computed by CPLEX.
Applied directly to the $t=0$ hardware samples, SCR reaches the CPLEX
optimum exactly ($\mathrm{AR} = 1$) for $n \in \{20, 30\}$ under unbalanced
penalization. Under hinge loss, combining the iterative warm-started XY mixer with
SCR produces solutions within $5\%$ of the CPLEX optimum for all
tested instance sizes, including the largest ($n = 40$, 120 qubits) executed on IBM
Heron processors. The iterative warm-started XY mixer alone is consistently outperformed
by at least one recovery-based variant, but the two techniques prove complementary: their
combination yields the best results at $n = 40$ under both encoding regimes, where
neither technique alone is sufficient. 
A careful circuit transpilation was key to achieve these results.
The combination of Hamiltonian truncation, saturation reordering, and fractional gates
(TRF) reduces the two-qubit gate depth to a constant independent
of problem size, at the cost of leaving out some of the problem structure. Truncation is the single most impactful technique: it simultaneously reduces
logical depth by up to $13\times$ and significantly reduces connectivity overhead on the
topology of \texttt{ibm\_fez}, a prerequisite for the reordering step to be effective on
hardware.

Unbalanced penalization outperforms hinge-loss constraint handling. This shows the merits of folding the constraints into the cost operator.
Our work extends, in three ways, the unbalanced penalization framework of Ref.~\cite{montanez2024unbalanced}, which used a single global pair $(\lambda_1, \lambda_2)$ for all constraints. First, we assign independent multiplier pairs per constraint sense since the asymmetric nature of Eq.~\eqref{eq:penalty} and disparate coefficient scales demand sense-specific tuning. Second, our coefficient normalization, done before QUBO conversion, ensures that objective and penalty terms operate at comparable scales and enables multiplier transfer across problem sizes. Finally, selecting $\lambda$ by search alone at every problem size is expensive. 
We therefore reuse the reference penalty factors, rescaled linearly with the target instance size.

For the unbalanced-penalization encoding, the linear-ramp schedule
achieves a mean AR $=1.386$, significantly outperforming random
initialization over the tested intervals.  No such advantage is observed for hinge loss, suggesting that the benefit of structured initialization depends on the quality of the cost landscape.

A natural extension of our work is to scale the pipeline to larger problem
instances as quantum processors with higher qubit counts become available. The
present results suggest that the depth scaling and near-constant two-qubit gate count
are robust properties of the TRF compilation strategy; verifying that these
properties --- and the near-optimal solution quality --- persist as $n$ grows beyond
the $n = 40$ instances tested here would consolidate the case for the quantum approach
on industrially relevant problem sizes ~\cite{abbas2024challenges}. Furthermore, we believe that it may be possible to design better circuit approximation and transpilation methods that natively accommodate the structure of the $XY$ mixer that preserves the one-hot constraints.
In addition, it would be interesting to undertake an extensive benchmarking against classical solvers, including, for example, simulated annealing and Tabu search.
Finally, while this work has focused on credit line optimization, the pipeline is directly applicable to any combinatorial problem admitting one-hot constraints.

In summary, our work shows a quantum-based pipeline to optimize credit lines. Such problems may prove vital in identifying a candidate workload for future studies of quantum advantage in industry relevant settings.

\section{\label{sec:discaimer}Disclaimer}

This paper is provided solely for informational purposes as an academic contribution by the authors to the research community and does not represent, reflect, or constitute the views, policies, positions, or practices of American Express or its affiliates. Nothing in this paper should be cited or relied upon as evidence of, or support for, the business views, policies, positions, or practices of American Express or its affiliates.

% Bibliography – adjust style as needed; quantumarticle works well with numeric styles
%\bibliographystyle{unsrt} % or use quantum.bst if in template
\bibliography{ref}

\appendix

\section{QUBO Formulation and Hamiltonian}
\label{sec:hamiltonian}

To optimize credit lines with QAOA we encode the problem as a QUBO
and subsequently map it to an Ising Hamiltonian. This can be achieved by
first, converting the inequality constraints to equality constraints via slack
variables and incorporating the constraints into the objective function as
quadratic penalty terms.

\subsection*{Slack Variable Encoding}

The budget constraint \eqref{cost constraint} and the return constraint
\eqref{return constraint} are inequalities, which are not directly amenable to
penalty-based encodings. We convert them to equalities by introducing non-negative
slack variables $S_B \geq 0$ and $S_R \geq 0$:

\begin{align}
    \sum_{i=0}^{n-1}\sum_{j=0}^{\ell_i} c_{ij}\, x_{ij} + S_B &= C, \label{eq:budget_eq} \\[4pt]
    \sum_{i=0}^{n-1} r_i \sum_{j=0}^{\ell_i} c_{ij}\, x_{ij} - S_R &= R. \label{eq:return_eq}
\end{align}

Since quantum computers operate on binary variables, the slack variables
\begin{equation}
    S_B = \sum_{a=-a_B^-}^{a_B^+} 2^a\, x_{Ba}, \qquad
    S_R = \sum_{a=-a_R^-}^{a_R^+} 2^a\, x_{Ra},
\end{equation}are
encoded using a binary fixed-point representation with $a_B$ and $a_R$ ancilla
qubits.
Here $x_{Ba}, x_{Ra} \in \{0,1\}$. The upper limits $a_B^+$ and $a_R^+$
determine the maximum representable value, while the lower limits $a_B^-$ and
$a_R^-$ determine the precision of the representation, i.e., $2^{-a_B^-}$ and
$2^{-a_R^-}$, respectively. The total number of ancilla qubits is
$a_B = a_B^+ + a_B^- + 1$ and $a_R = a_R^+ + a_R^- + 1$.

\subsection*{Penalty Hamiltonian}

The constrained problem is reformulated as an unconstrained one by adding each
constraint as a weighted quadratic penalty to the objective:

\begin{equation}
    \mathcal{H}(\mathbf{x}) = O(\mathbf{x})
    + \lambda_{eq} \, P_{eq}(\mathbf{x})
    + \lambda_{b} \, P_b(\mathbf{x})
    + \lambda_{r} \, P_r(\mathbf{x}),
    \label{eq:penalized_obj}
\end{equation}

where the penalty terms are

\begin{align}
    P_{eq}(\mathbf{x}) &:= \sum_{i=0}^{n-1}
        \left(\sum_{j=0}^{\ell_i} x_{ij} - 1\right)^2, \label{eq:Peq} %\\[4pt]
\end{align}
\begin{align}
    P_b(\mathbf{x})  &:= \left(\sum_{i=0}^{n-1}\sum_{j=0}^{\ell_i} c_{ij}\, x_{ij} + S_B - C\right)^2, \label{eq:Pb} %\\[4pt]
\end{align}
\begin{align}
    P_r(\mathbf{x})  &:= \left(\sum_{i=0}^{n-1} r_i \sum_{j=0}^{\ell_i} c_{ij}\, x_{ij} - S_R - R\right)^2, \label{eq:Pr}
\end{align}

and $\lambda_{eq}$, $\lambda_{b}$, $\lambda_{r}$ are positive penalty
coefficients chosen large enough to enforce feasibility. A sufficient condition
is that each penalty coefficient exceeds the range of the objective function
$O(\mathbf{x})$ over all feasible solutions \cite{lucas2014ising}.

\subsection*{Mapping to a Hamiltonian}

To obtain the Hamiltonian, we perform the change of variables $2x_{ij} = 1-z_{ij}$ and then promote the $z_{ij}$ variables to Pauli-Z operators $Z_{ij}$. The same substitution applies to the ancilla variables $x_{Ba}$ and $x_{Ra}$.
Under this mapping, the penalized objective \eqref{eq:penalized_obj} becomes
the problem Hamiltonian $H_C$, which is diagonal in the computational basis:

\begin{equation}
    H_C = H_O + H_{\textrm{eq}} + H_{\textrm{budget}} + H_{\textrm{return}}.
    \label{eq:total_hamiltonian}
\end{equation}

Each term is obtained by substituting the qubit mapping above into the corresponding term of  \eqref{eq:penalized_obj}. Expanding the products
yields an operator that is at most \emph{2-local}, i.e., it contains only
single-qubit $Z$ terms and two-qubit $ZZ$ interaction terms:

\begin{align}
    H_O &= \sum_{i,k} \Lambda_{ik} \sum_{j,l}
            \frac{c_{ij}\, c_{kl}}{4}
            \left(I - Z_{ij} - Z_{kl} + Z_{ij}Z_{kl}\right), & \label{eq:HO} %\\[6pt]
\end{align}
\begin{align}
    H_{\textrm{eq}} &= \lambda_{eq} \sum_{i=0}^{n-1}
              \Biggl[
                  \left(\frac{\ell_i - 1}{2}\right)^2
                  - \frac{\ell_i - 1}{2}\sum_{j} Z_{ij} \nonumber \\
           &\qquad\qquad\qquad
                  + \frac{1}{4}\sum_{j \neq j'} Z_{ij}Z_{ij'}
              \Biggr], & \label{eq:Heq} %\\[6pt]
\end{align}
\begin{align}
    H_{\textrm{budget}} &= \lambda_{b}
              \Biggl(
                  \alpha_b
                  - \frac{1}{2}\sum_{i,j} c_{ij}\, Z_{ij} \nonumber \\
           &\qquad\qquad
                  - \frac{1}{2}\sum_{a=-a_B^-}^{a_B^+} 2^a\, Z_{Ba}
              \Biggr)^2, & \label{eq:Hbudget} %\\[6pt]
\end{align}
\begin{align}
    H_{\textrm{return}} &= \lambda_{r}
              \Biggl(
                  \alpha_r
                  - \frac{1}{2}\sum_{i,j} r_i\, c_{ij}\, Z_{ij} \nonumber \\
           &\qquad\qquad
                  + \frac{1}{2}\sum_{a=-a_R^-}^{a_R^+} 2^a\, Z_{Ra}
              \Biggr)^2, & \label{eq:Hreturn}
\end{align}

where the scalar offsets are defined as

\begin{align}
    \alpha_b &:= \frac{1}{2}\sum_{i,j} c_{ij}
              + \frac{1}{2}\sum_{a=-a_B^-}^{a_B^+} 2^a - C, \\[4pt]
    \alpha_r &:= \frac{1}{2}\sum_{i,j} r_i\, c_{ij}
              - \frac{1}{2}\sum_{a=-a_R^-}^{a_R^+} 2^a - R.
\end{align}

The 2-locality of $H_C$ is a desirable property, as it means the corresponding
QAOA circuit requires only single-qubit and two-qubit gates, which are native
operations on most quantum hardware platforms.

\section{Fractional gates} \label{app:fractional}

Fractional gates consist of using the following gates in IBM Quantum Heron devices: $R_{ZZ}(\theta)$ for $0<\theta\leq \pi/2$ and $R_X(\theta)$ for any $\theta$ \cite{ibm_fractional_gates_2024, ibm_fractional_gates_docs}. These gates, however, are not compatible with Pauli twirling~\cite{wallman2016twirling}, probabilistic error cancellation (PEC)~\cite{vandenberg2023pec} or Zero-noise extrapolation (ZNE)~\cite{temme2017mitigation} with probabilistic error amplification \cite{Kim_2023, kim2023evidence}.

The fractional angles are implemented by physically changing the properties of the control pulses applied to the qubits. This allows us, for example, to implement an $R_{ZZ}(\theta)$ gate directly instead of decomposing it into two CZ gates and a $R_Z(\theta)$ gate which takes twice as much time on the hardware.

\section{Complexity analysis} \label{app:complexity}

A practical implementation of the proposed algorithm must remain tractable as the
problem size grows. We therefore analyze the computational complexity of each stage
of the pipeline---Hamiltonian truncation, gate reordering, circuit sampling,
variational optimization, and self-consistent recovery---to identify the bottlenecks
and to justify the design choices, in particular the SWAP-layer truncation parameter
$k$, which controls the trade-off between circuit expressibility and classical
pre-processing cost. The analysis is parameterized by the number of qubits $n_{\text{qubits}}$, the
SWAP-layer budget $k$, the highest maximum level across all customers $\ell$, the circuit depth $p$, the
number of shots $N_{\text{shots}}$, and the iteration counts $n_{\text{iter}}^{\text{opt}}$
and $n_{\text{iter}}^{\text{rec}}$.

\subsection{Truncation}

The Hamiltonian truncation requires $\mathcal{O}(n_{\text{qubits}}^2)$ time to compute the adjacency matrix of the graph corresponding to $H_C$, the SWAP-strategy mask, and apply the mask to the coefficient matrix, since all three operations involve $n_{\text{qubits}} \times n_{\text{qubits}}$ matrices. The truncated Hamiltonian contains $\mathcal{O}(kn_{\text{qubits}})$ terms, where $k$ is the maximum number of SWAP layers allowed. This follows from the linear SWAP strategy, under which an interaction between qubits $i$ and $j$ is retained if and only if $|i-j| \leq 2k+1$.

\subsection{Hamiltonian reordering}

The saturation reordering algorithm performs a vertex coloring on the conflict graph of the Hamiltonian terms. Computing the neighbors of a given term requires iterating over all $n_{\text{qubits}}$ cliques, each of size $\mathcal{O}(k)$, at a cost of $\mathcal{O}(kn_{\text{qubits}})$ per term. Since there are $\mathcal{O}(kn_{\text{qubits}})$ terms to color, the total cost of the coloring is $\mathcal{O}(k^2n_{\text{qubits}}^2)$. Reordering the gates according to the resulting coloring takes $\mathcal{O}(kn_{\text{qubits}})$, giving an overall complexity for this step of $\mathcal{O}(k^2n_{\text{qubits}}^2)$.

\subsection{Circuit sampling}

The circuit consists of three parts. The initialization layer prepares the unary superposition state independently for each group, yielding a depth of $\mathcal{O}(\ell)$, where $\ell = \max_i \ell_i$. The cost layer, whose depth is $\mathcal{O}(k)$ due to the saturation edge coloring of the truncated Hamiltonian, is repeated $p$ times, contributing $\mathcal{O}(pk)$ to the total depth. The XY mixer, which acts independently on each group and has depth $\mathcal{O}(\ell)$, is also repeated $p$ times, contributing $\mathcal{O}(p\ell)$. Accounting for $N_{\text{shots}}$ circuit executions, the total cost of circuit sampling is

\begin{equation}
    \mathcal{O}\!\left(N_{\text{shots}}\left(\ell + p(k + \ell)\right)\right).
\end{equation}

\subsection{Optimization loop}

Each iteration of the optimization loop consists of sampling the circuit and evaluating the objective function. The objective evaluation processes the quadratic terms of the cost function in $\mathcal{O}(n_{\text{qubits}}^2)$, the equality constraints in $\mathcal{O}(n_{\text{qubits}})$ (one term per variable), and the two inequality constraints in $\mathcal{O}(n_{\text{qubits}})$, giving a total evaluation cost of $\mathcal{O}(n_{\text{qubits}}^2)$ per sample. Computing the CVaR over all samples requires sorting, which takes $\mathcal{O}(N_{\text{shots}} \log N_{\text{shots}})$, dominated by $\mathcal{O}(N_{\text{shots}})$ for practical purposes. The overall complexity of the optimization loop over $n_{\text{iter}}^{\text{opt}}$ iterations is therefore

\begin{equation}
\begin{split}
    \mathcal{O}\!\left(n_{\text{iter}}^{\text{opt}}\, N_{\text{shots}}\left(p(k+\ell) + n_{\text{qubits}}^2\right)\right) 
    \\ \approx
    \mathcal{O}\!\left(n_{\text{iter}}^{\text{opt}}\, N_{\text{shots}}\, n_{\text{qubits}}^2\right),
\end{split}
\end{equation}

where the approximation holds when $n_{\text{qubits}}^2 \gg p(k+\ell)$, which is the relevant regime for large problem instances with small $k$.

\subsection{Iterative warm-started XY mixer}

The IWSXY runs for $T$ outer iterations. Each iteration consists of
three steps: circuit sampling, a probability update, and a circuit
re-compilation to encode the updated initial state and mixer angles.
$N_{\text{shots}}$ bitstrings from the parameterized circuit, at the
cost derived in the circuit-sampling analysis above:
$\mathcal{O}(N_{\text{shots}}(\ell + p(k+\ell)))$.
The cost $\tilde{O}(\mathbf{x})$ is
evaluated classically for each sample, requiring $\mathcal{O}(n_{\text{qubits}}^2)$
per bitstring (dominated by the quadratic objective), giving
$\mathcal{O}(N_{\text{shots}} n_{\text{qubits}}^2)$ per iteration.
The Boltzmann weights
(Eq.~\eqref{Boltzmann}) are computed from the $N_{\text{shots}}$
samples and each probability corresponds to a qubit, therefore giving $\mathcal{O}(N_{\text{shots}}\,n_{\text{qubits}})$
The warm-started mixer angles
$\phi_1,\phi_2$ (Eq.~\eqref{eq:wsxy}) are recomputed from the updated
probabilities $P_{il}^{(t)}$. This requires $\mathcal{O}(n_{\text{qubits}})$
arithmetic operations (one pair $(\phi_1,\phi_2)$ per qubit pair
within each customer block).

The dominant cost per iteration is the objective evaluation at
$\mathcal{O}(N_{\text{shots}} n_{\text{qubits}}^2)$, identical to one iteration of
the optimization loop. The total complexity of the IWSXY over $T$
iterations is therefore
\begin{equation}
    \mathcal{O}\!\left(T\, N_{\text{shots}}\, n_{\text{qubits}}^2\right).
\end{equation}

\subsection{Self-consistent recovery}

The SCR then proceeds over $n_{\text{iter}}^{\text{rec}}$ iterations, each operating on the $N_{\text{shots}}$ samples produced by the circuit. Fixing the one-hot violations requires $\mathcal{O}(n_{\text{qubits}})$ per sample, giving $\mathcal{O}(N_{\text{shots}} n_{\text{qubits}})$; the same cost applies to the resampling step used to recover inequality feasibility. Computing the softmax weights requires evaluating the quadratic objective for each sample at $\mathcal{O}(n_{\text{qubits}}^2)$ per sample, giving $\mathcal{O}(N_{\text{shots}} n_{\text{qubits}}^2)$, which dominates. Finally, updating the group probabilities takes $\mathcal{O}(N_{\text{shots}} n_{\text{qubits}})$. The total complexity of the SCR is therefore

\begin{equation}
    \mathcal{O}\!\left(n_{\text{iter}}^{\text{rec}}\, N_{\text{shots}}\, n_{\text{qubits}}^2\right).
\end{equation}

This analysis shows that the pipeline scales polynomially with the number of qubits.

\section{Optimizing two-qubit gate depth}
\label{app:2q_depth}

\begin{table}[ht]
    \centering
    \caption{Two-qubit depth under all-to-all connectivity and the same basis gates 
             as \texttt{ibm\_fez}.}
    \label{tab:2q_depth_logical}
    \begin{tabular}{lcccccccc}
        \toprule
        $n$ & No Opt & T & R & F & TR & TF & RF & TRF \\
        \midrule
        10 & 108 & 60  & 54  & 60  & 19 & 36  & 33 & 16 \\
        20 & 208 & 110 & 96  & 110 & 19 & 61  & 54 & 16 \\
        30 & 308 & 160 & 136 & 160 & 19 & 86  & 74 & 16 \\
        40 & 408 & 210 & 176 & 210 & 19 & 111 & 94 & 16 \\
        \bottomrule
    \end{tabular}
\end{table}

We evaluate the effect of three circuit optimization techniques on the
two-qubit gate depth: Hamiltonian truncation (T), saturation reordering
(R), and fractional gates (F). For each number of customers $n\in \{10, 20, 30, 40\}$, a single
problem instance is generated and the circuit is compiled ten times to
account for variability in the transpilation process. We report results
under two compilation settings: a physical compilation targeting the
connectivity of \texttt{ibm\_fez} (Tab.~\ref{tab:2q_depth_physical}),
and a compilation assuming all-to-all connectivity using the same basis
gates (Tab.~\ref{tab:2q_depth_logical}). All experiments use $k=1$
SWAP layer and $p=1$ QAOA layer.

Truncation reduces depth substantially in both types of qubit couplings, compared to directly transpiling the circuit with Qiskit, referred to as \emph{No Opt}. Depth under T grows linearly with $n$. The standard deviation is zero in all cases, indicating that the
truncated circuit is fully determined by the truncation mask and is
unaffected by transpilation variability.

Under all-to-all connectivity, R achieves roughly a $2\times$ reduction in two-qubit depth relative to the unoptimized baseline, with the
improvement growing with problem size. However, on \texttt{ibm\_fez} R alone increases depth relative to the
unoptimized baseline, with the depth growing with problem size. This
suggests that the reordered circuit, while shallower under all-to-all
connectivity, has an interaction structure that is harder to route on
the coupling map of \texttt{ibm\_fez}. Truncation resolves this tension
by restricting interactions to geometrically local pairs before
reordering is applied.

Under all-to-all connectivity, fractional gates (F) alone produce depths identical to T
alone, suggesting that without routing overhead the compiler treats both
optimizations equivalently. On \texttt{ibm\_fez}, however, F alone
and T alone produce circuits with a depth that increases with $n$, indicating that fractional gates do
not reduce depth significantly on their own.

The combination TR produces the most significant qualitative
improvement: the two-qubit depth becomes nearly independent of problem
size on \texttt{ibm\_fez}, and exactly constant under all-to-all
connectivity. Both results are consistent with the theoretical
prediction that the depth of the reordered truncated cost layer is
$\mathcal{O}(k)$, bounded by the chromatic index of the truncated
interaction graph rather than by the number of qubits.

TRF achieves the lowest two-qubit depths across all problem sizes in
both settings, with a further reduction over TR alone while preserving
near-constant scaling with $n$.
The unoptimized circuit incurs substantial overhead when mapped to
hardware. Truncation alone reduces this overhead to the smallest value
among single techniques, confirming that the locally structured
interactions retained by truncation map efficiently to the hardware
topology. TR and TRF remain close to the all-to-all lower bound. In
contrast, R alone and F alone incur much larger overheads,
confirming that neither reordering nor fractional gates reduce depth significantly
on their own. These results highlight that truncation is the critical
ingredient for hardware efficiency: it simultaneously reduces the
depth under all-to-all connectivity and minimizes the overhead
introduced by the coupling map constraints. Crucially, however, T does not implement all of the two-local terms of $H_C$ in the QAOA circuit.

\section{Statistical Evaluation Metrics}
\label{app:metrics}

We report three quantities used throughout Sec.~ \ref{sec:unbalanced_vs_hinge} to evaluate quality. (i) The approximation ratio (AR) of a run is the objective of the best feasible sample, normalized by the classical optimum obtained with CPLEX:
\begin{equation}
\mathrm{AR} = \frac{E_{\textrm{BF}}}{E_{\textrm{CPLEX}}}.
\label{eq:AR}
\end{equation}
Here $E_{\textrm{BF}} = \min\{O(\mathbf{x}) : \mathbf{x}\textrm{ is feasible}\}$ and $E_{\text{CPLEX}}$ is the exact classical optimum of $O(\mathbf{x})$ over feasible solutions. Here, $x$ is feasible if it satisfies all three constraints (\ref{equality constraints})-(\ref{return constraint}). Since $\Lambda$ is a covariance matrix it is positive semi-definite, $O(\mathbf{x}) = \mathbf{z}^\top \Lambda \mathbf{z} \geq 0$ for every $\mathbf{x}$, where $z_i = \sum_j c_{ij} x_{ij}$. Therefore, $E_{\textrm{BF}}$ and $E_{\textrm{CPLEX}}$ are non-negative, and the AR cannot change sign and is well-defined as a ratio of non-negative energies. Since $E_{\text{CPLEX}}$ is the global minimum over feasible solutions, $\mathrm{AR} \geq 1$ always, with $\mathrm{AR}=1$ if and only if the sample matches the CPLEX optimum. Runs without feasible samples have an undefined AR and are reported separately.

(ii) The feasibility rate $\eta$ of a run is the fraction of its samples that satisfy every problem constraint,
\begin{equation}
\eta = \frac{1}{N_{\textrm{shots}}}\sum_{j=1}^{v}
\mathbb{l}[\mathbf{x}_j \text{ satisfies all constraints}],
\label{eq:feasrate}
\end{equation}
with $N_{\textrm{shots}} = 8{,}192$ shots per run and $\mathbb{l}$ the indicator function. Therefore, $\eta$ is an estimate of the true feasibility probability of the distribution from which the samples are drawn.

(iii) The Mann-Whitney $U$ test allows us to evaluate pairwise differences between two runs, for example hinge loss versus unbalanced penalization, or two different initialization strategies. For two runs with $n_1$ and $n_2$ samples, the Mann-Whitney $U$ is defined by

\begin{equation}
U = \min(U_1, U_2), \qquad U_1 = R_1 - \frac{n_1(n_1+1)}{2},
\label{eq:mannwhitney}
\end{equation}
where $R_1$ and $R_2$ are the rank sum of the objective values of the samples in the first and second run, respectively,  calculated from the $n_1+n_2$ pooled and jointly ranked samples. We chose the Mann-Whitney test over a standard $t$-test to avoid assuming normality, which is critical for our small sample sizes. For example, $n = 3$ for the linear ramp endpoints and $n=10$ for the QAOA angle optimization initialized from random points. We treat results $\textrm{p}$-values$<0.05$ as statistically significant and $0.1$ as suggestive.

\end{document}